\documentclass[11pt,letterpaper]{article}
\usepackage[T1]{fontenc}
\usepackage{lmodern}
\usepackage[margin=1in]{geometry}
\usepackage{amsmath,amssymb,graphicx,booktabs,longtable,array,makecell,multirow}
\usepackage[numbers,sort&compress,square]{natbib}
\usepackage[hidelinks]{hyperref}
\let\articlemaketitle\maketitle
\usepackage[blocks]{authblk}
\let\maketitle\articlemaketitle

\newcolumntype{L}[1]{>{\raggedright\arraybackslash}p{#1}}
\newcolumntype{C}[1]{>{\centering\arraybackslash}p{#1}}

\title{\Large One-Year Survival After Acute-Care Hospitalization for Uterine, Tubo-Ovarian, and Cervical Malignancies: Cox Regression, Restricted Mean Survival Time, and Hierarchical Bayesian Time-Varying Survival Modeling}
\author{Sunday A. Adetunji}
\affil{Department of Biostatistics \& Epidemiology\\
College of Health, Oregon State University\\
Corvallis, OR, USA\\
\href{mailto:sundayadetunjisa@gmail.com}{sundayadetunjisa@gmail.com}}

\author{Rhoda Oyewusi}
\affil{Department of Nursing \& Midwifery\\
Alfiort Hospital\\
Lagos, NG\\
\href{mailto:royebunmi@gmail.com}{royebunmi@gmail.com}}
\date{}

\begin{document}
\maketitle
\noindent\emph{Accepted for publication in the International Journal of Clinical Obstetrics and Gynaecology.}\par
\begin{abstract}
\noindent\textbf{Background.} Population-based cancer survival estimates may not characterize prognosis after acute hospitalization, when metastatic disease, comorbidity, emergency presentation, and severity of illness shape short-term outcomes. We compared one-year all-cause survival after hospitalization among women with uterine, tubo-ovarian, and cervical malignancies.

\noindent\textbf{Methods.} We conducted a retrospective patient-level cohort study in MIMIC-IV. The primary outcome was all-cause mortality through 365 days. We estimated Kaplan--Meier survival, 365-day restricted mean survival time (RMST), multivariable Cox proportional-hazards models with robust covariance, model-standardized survival, and a hierarchical Bayesian piecewise-exponential model across five prespecified intervals. Missingness was characterized by source and mechanism, with survival-informed multiple imputation in sensitivity analyses.

\noindent\textbf{Findings.} Among 1{,}590 women, 768 had uterine, 646 tubo-ovarian, and 176 cervical malignancy; 309 died within 365 days. One-year mortality was 18.4\% (95\% CI 15.8--21.3), 21.4\% (18.4--24.7), and 17.0\% (12.2--23.5), respectively; corresponding RMSTs were 320.5, 312.2, and 327.6 days. In the case-mix Cox model, tubo-ovarian malignancy was associated with higher mortality than uterine malignancy (hazard ratio [HR] 1.30, 95\% CI 1.02--1.66). After additional adjustment for metastatic solid tumor, non-cancer comorbidity, and emergency/urgent presentation, the estimate shifted below 1 (HR 0.76, 95\% CI 0.57--1.00; $p=0.054$). The cervical-versus-uterine HR was 0.87 (0.56--1.36). Bayesian estimates were concordant: the tubo-ovarian-versus-uterine HR was 0.789 (95\% CrI 0.582--1.067), with 94.1\% posterior probability of HR $<1$. Bayesian standardized 365-day mortality was 21.5\% (18.7--24.4), 17.9\% (15.4--20.5), and 19.6\% (14.3--25.5), respectively. Results were materially consistent across phenotype, ICU, missing-data, and prior-sensitivity analyses.

\noindent\textbf{Interpretation.} One-year mortality was substantial after hospitalization for gynecologic malignancy. The excess tubo-ovarian mortality seen in the case-mix model did not persist after accounting for metastatic disease, comorbidity, and emergency presentation; frequentist and Bayesian adjusted estimates instead favored a lower hazard relative to uterine malignancy, although their intervals included the null.
\end{abstract}

\section{Introduction}

Gynecologic malignancies comprise biologically and clinically heterogeneous diseases whose population burden remains substantial despite major advances in screening, surgery, systemic therapy, molecular stratification, and maintenance treatment. Endometrial, epithelial ovarian, fallopian-tube, and cervical cancers differ in age at presentation, routes of dissemination, International Federation of Gynecology and Obstetrics (FIGO) stage distribution, therapeutic pathways, and population survival. Contemporary global cancer estimates continue to identify cancers of the female genital tract as major contributors to incident cancer and cause-specific mortality, while recent literature emphasizes increasingly molecularly defined disease states and treatment selection~\citep{crosbie,lheureux,cohen,bray,renz}. Therapeutic progress has been particularly rapid in advanced endometrial and epithelial ovarian cancer, including immune-checkpoint inhibition and poly(ADP-ribose) polymerase (PARP) inhibitor maintenance, which have altered expectations for progression-free and overall survival in highly selected trial-eligible cohorts~\citep{mirza,eskander,moore,acog}.

The clinical state represented by acute hospitalization is different from the state represented in population registries or randomized trials. Hospitalized patients may present with postoperative complications, infection, bowel or urinary obstruction, thromboembolism, bleeding, organ dysfunction, treatment toxicity, cancer-associated symptoms, or progression of advanced disease. Critical-care admission further selects a subgroup with high physiologic severity. Existing work in gynecologic oncology has described postoperative critical-care use and, more recently, outcomes among critically ill women with gynecologic malignancies in the Medical Information Mart for Intensive Care IV (MIMIC-IV) and the Electronic Intensive Care Unit Collaborative Research Database (eICU)~\citep{chen,thomakos}. Early mortality also varies across demographic and social strata, emphasizing that prognosis cannot be reduced to primary cancer site alone~\citep{lee2024}.

This acute-care selection process introduces a profound selection bias and left-truncation, which threatens the external validity of registry-derived survival estimates. Population survival curves rely on a clean baseline at initial diagnosis; conversely, hospital-based cohorts capture patients at varying, advanced stages of their disease trajectory. Entry into the acute-care system is heavily conditioned on clinical indicators like emergency presentation, metastatic progression, high comorbidity index, and healthcare access. Applying registry baseline expectations directly to a hospitalized cohort therefore creates a confounding-by-indication problem, leading to flawed prognostic assumptions. While the MIMIC-IV database provides rich longitudinal data across a decade of source years, its mortality architecture restricts tracking to a fixed one-year outcome window rather than uniform multi-year survival~\citep{johnson,physionet}. This constraint favors a carefully defined one-year estimand utilizing clinically interpretable landmark risks, restricted mean survival time (RMST), and time-varying hazard summaries.

The second challenge is methodology, as relying solely on a constant relative risk metric can obscure critical non-proportional hazards. This is particularly true when acute clinical events or inpatient interventions induce highly dynamic, time-dependent risk trajectories. Furthermore, relative hazard ratios fail to quantify absolute risk, which limits their utility for shaping bedside prognosis and patient counseling. Modern clinical epidemiology therefore benefits from multifaceted estimands that capture both relative and absolute dimensions: Kaplan--Meier survival functions, landmark mortality, RMST, standardized absolute risks, and flexible Bayesian time-varying models~\citep{kaplan,cox,grambsch,royston,uno,trinquart,brard,siddique,murray,li,vehtari}. When utilizing secondary electronic health records, these analytical frameworks must rigorously account for structural data challenges, including differential misclassification (phenotyping errors), missing confounding covariates, alpha-error inflation from multiplicity, and overall computational reproducibility~\citep{strobe,record,whiteroyston,white2011,bartlett,sterne,tarmos}.

We therefore evaluated one-year all-cause survival following the index acute-care hospitalization among women with uterine, tubo-ovarian, and cervical malignancy phenotypes in the MIMIC-IV database. We prespecified three core objectives: first, to characterize unadjusted and covariate-adjusted survival across the three gynecologic oncology phenotypes; second, to quantify absolute mortality and RMST at clinically relevant landmark intervals through one year; and third, to evaluate the robustness of these associations using a series of sensitivity analyses across varying phenotype definitions, ICU admission status, missing-data assumptions, frequentist estimators, and a hierarchical Bayesian piecewise-exponential model. Because cancer phenotype represents a non-manipulable exposure and critical oncologic variables (such as stage and grade) are incompletely captured in secondary health records, all estimates are explicitly interpreted as descriptive prognostic associations rather than causal effects, acknowledging the potential for residual confounding.

\section{Methods}

\subsection{Study design, reporting framework, and data source}

We conducted a retrospective longitudinal cohort study using MIMIC-IV, a deidentified electronic health record database derived from Beth Israel Deaconess Medical Center. The design and reporting structure adhered to the Strengthening the Reporting of Observational Studies in Epidemiology (STROBE) statement and the REporting of studies Conducted using Observational Routinely-collected health Data (RECORD) guidelines for observational studies using routinely collected health data~\citep{strobe,record}. MIMIC-IV contains hospital admissions, diagnoses, demographic variables, ICU encounters, and mortality tracking. The database functions as an acute-care electronic health record (EHR) resource rather than a population cancer registry; the sampling frame therefore comprises patients reaching hospital care within the MIMIC data-generating mechanism.

The primary estimand was the association between gynecologic malignancy phenotype at the index acute-care admission and all-cause mortality through a 365-day horizon. The analytic unit was the patient, with each individual contributing a single index admission. All inferences were explicitly conditioned on index hospital entry, acknowledging that this selection framework restricts our target population to an inpatient cohort.

\subsection{Phenotype definitions and cohort construction}

We defined three primary phenotype families using ICD-9-CM and ICD-10-CM diagnostic classification schemas. Uterine malignancy comprised ICD-10-CM C54.* or C55 and ICD-9-CM 182.* or 179. Tubo-ovarian malignancy comprised ICD-10-CM C56.* or C57.0 and ICD-9-CM 183.0 or 183.2. Cervical malignancy comprised ICD-10-CM C53.* and ICD-9-CM 180.*. The classification rules were strictly anatomical: C55/179 was pooled with corpus-uteri codes to preserve information but was not relabeled as endometrial cancer; fallopian-tube C57.0/183.2 was pooled with ovarian malignancy, consistent with contemporary pathological concepts of tubo-ovarian lineage, while residual C57 codes remained outside the primary tubo-ovarian phenotype~\citep{acog,renz,seer}.

Codes within the same phenotype family were considered concordant. Patients presenting with codes from multiple primary phenotype families across the longitudinal MIMIC record were excluded from the primary site analysis, as administrative coding cannot differentiate true synchronous primary malignancies. Secondary phenotype definitions included vulvovaginal malignancy (C51/C52; conservatively ICD-9-CM 184.0--184.4), residual other/ambiguous gynecologic malignancies, and gestational trophoblastic disease; these sub-cohorts were excluded from the primary comparison due to heterogeneous survival profiles.

The index date was operationalized as the admission timestamp of the index hospitalization containing a qualifying primary phenotype. The primary analysis included the qualifying code in any diagnostic position. Prespecified sensitivity analyses restricted the exposure definition to the first five diagnostic positions, to the principal diagnosis, or to restricted core-site codes C54/182, C56/183.0, and C53/180.

\subsection{Outcome and follow-up}

The primary outcome was all-cause mortality by day 365 after index admission, using \texttt{patients.dod} supplemented by \texttt{admissions.deathtime} for in-hospital deaths. Secondary landmarks were in-hospital, 30-day, 90-day, 180-day, and 270-day mortality. For participant $i$, observed follow-up was defined as
\begin{equation}
T_i=\min\{D_i-A_i,\;365\},\qquad \Delta_i=I(D_i-A_i\le 365),
\end{equation}
where $A_i$ is the index admission date, $D_i$ is the recorded death date ($D_i=\infty$ when no death was recorded), and $\Delta_i$ is the death indicator. Same-day deaths were assigned 0.5 day for numerical stability in time-to-event software without changing landmark classification.

MIMIC-IV spans source calendar years 2008--2022, yet mortality observability is right-censored exactly one year after a patient's last hospital discharge. Uniform multi-year overall survival after the index admission is therefore unavailable without introducing informative censoring driven by later healthcare utilization~\citep{johnson,physionet}. We therefore restricted the maximum follow-up horizon to a fixed 365-day mortality estimand. Because the last discharge cannot precede the index admission, death ascertainment was complete through day 365 for every patient, and no patient was censored before the horizon.

\subsection{Covariates}

Age at index admission was reconstructed from \texttt{anchor\_age}, \texttt{anchor\_year}, and index admission year. Because ages above 89 years are deidentified, age was truncated at 90 years for modeling and represented by a four-degree-of-freedom B-spline plus an indicator for age 90 years or older. Race/ethnicity was grouped as White, Black, Hispanic/Latino, Asian, or Other/Unknown. Insurance was grouped as Medicare, Medicaid, Private, or Other/Unknown. Calendar era was represented by \texttt{anchor\_year\_group}.

Clinical-burden variables included a diagnosis-derived non-cancer Charlson comorbidity score, metastatic solid tumor, and emergency/urgent admission. Charlson components followed established ICD-9-CM/ICD-10 coding algorithms~\citep{charlson,quan2005,quan2011}. Age and malignant/metastatic cancer weights were removed from the summary Charlson score to avoid mechanically double-counting cancer and age; metastatic solid tumors were entered separately. ICU admission during the index hospitalization was treated as a severity/subgroup variable rather than a required primary adjustment variable because ICU use may occur downstream of acute clinical deterioration.

\subsection{Missing-data framework}

Missingness was classified according to data provenance rather than treated as a single statistical state. We distinguished true source absence (NULL/blank), explicit nonresponse such as UNKNOWN or PATIENT DECLINED, known but collapsed categories, structural absence, and outcome censoring. Age and sex were eligibility variables. Cancer phenotype, event status, ICU absence, Charlson components, metastatic disease, and diagnosis-derived binary variables were not imputed because their zero/absence state was part of the operational variable definition.

The primary analysis retained explicit race/insurance nonresponse within Other/Unknown. Two prespecified multiple-imputation (MI) sensitivity analyses used survival-informed fully conditional specification (FCS). Strict MI imputed true source-missing race/insurance only. Expanded missing-at-random (MAR) MI additionally treated explicit nonresponse as missing solely as a sensitivity assumption. The imputation models included all substantive-model predictors, the event indicator, and the Nelson--Aalen cumulative hazard at observed follow-up, following Cox-compatible imputation principles~\citep{whiteroyston,white2011,bartlett,sterne,tarmos}. The same spline representation of age used in the substantive model was supplied to the imputation procedure. Thirty imputations were generated after chained-equation burn-in. Site coefficients and robust covariance matrices were pooled on the log-hazard scale with Rubin's rules. For $m$ completed datasets, the pooled coefficient was
\begin{equation}
\bar Q=\frac{1}{m}\sum_{j=1}^{m}Q_j,
\end{equation}
the within-imputation variance was
\begin{equation}
\bar U=\frac{1}{m}\sum_{j=1}^{m}U_j,
\end{equation}
the between-imputation variance was
\begin{equation}
B=\frac{1}{m-1}\sum_{j=1}^{m}\bigl(Q_j-\bar Q\bigr)^2,
\end{equation}
and the total variance was
\begin{equation}
T=\bar U+\Bigl(1+\frac{1}{m}\Bigr)B.
\end{equation}
We reported pooled HRs, 95\% CIs, $p$ values, relative increase in variance, fraction of missing information (FMI), and relative efficiency. Missingness-indicator models were descriptive; dependence of missingness on observed variables was interpreted as inconsistent with a simple MCAR structure rather than proof of MAR.

\subsection{Descriptive and unadjusted survival analysis}

Continuous characteristics were summarized by median and interquartile range (IQR); categorical variables by count and percentage. Overall differences used Kruskal--Wallis or chi-square tests as appropriate. Because large-sample hypothesis tests can overstate clinically trivial imbalance, maximum absolute pairwise standardized mean differences (SMDs) were reported alongside $p$ values~\citep{austin2009}.

Kaplan--Meier survival for phenotype $g$ was estimated as
\begin{equation}
\hat S_g(t)=\prod_{t_j\le t}\Bigl(1-\frac{d_{gj}}{n_{gj}}\Bigr),
\end{equation}
where $d_{gj}$ is the number of deaths and $n_{gj}$ the risk set immediately before event time $t_j$~\citep{kaplan}, with 95\% CIs based on the Greenwood variance on the log--log scale. The global three-phenotype comparison used the log-rank test. Pairwise log-rank comparisons were Holm adjusted.

RMST through $\tau=365$ days was
\begin{equation}
\mathrm{RMST}_g(365)=\int_0^{365}\hat S_g(t)\,dt,
\end{equation}
with patient-level bootstrap 95\% CIs~\citep{royston,uno,trinquart}. RMST was retained as an absolute time-scale estimand irrespective of proportional-hazards diagnostics.

\subsection{Cox proportional-hazards models}

The Cox model was
\begin{equation}
h_i(t\mid X_i)=h_0(t)\exp\bigl(X_i^{\top}\beta\bigr).
\end{equation}
Model~1 adjusted for phenotype, spline-modeled age, age 90 years or older, race/ethnicity, insurance, and anchor-year group. Model~2 added non-cancer Charlson score, metastatic solid tumor, and emergency/urgent admission. Efron handling of ties and Huber--White sandwich covariance were used~\citep{cox,grambsch}.

The primary site coefficients were interpreted within the model in which they were estimated. The global contribution of phenotype was assessed by likelihood-ratio comparison of full and reduced models when computationally comparable. Scaled Schoenfeld residual rank-trend tests assessed proportional hazards~\citep{grambsch}. A site coefficient with evidence of non-proportionality was treated as a time-average summary rather than a constant biological effect.

\subsection{Standardization and absolute risk}

Model-2 survival was standardized to the empirical covariate distribution by g-computation. For phenotype $g$,
\begin{equation}
\hat S_g^{\mathrm{std}}(t)=\frac{1}{N}\sum_{i=1}^{N}\hat S\{t\mid G_i=g,\,L_i\},
\end{equation}
where $L_i$ denotes the observed covariate vector. Standardized mortality was $1-\hat S_g^{\mathrm{std}}(365)$. Patient-level bootstrap resampling evaluated the stability of the Cox-standardized estimates. Cox standardization is presented as an adjusted-survival summary, while complete numerical absolute-risk uncertainty is supplied by the independently specified Bayesian standardization.

\subsection{Bayesian piecewise-exponential survival model}

A hierarchical Bayesian piecewise-exponential model allowed cancer-site associations to vary across 0--30, 31--90, 91--180, 181--270, and 271--365 days. In interval $j$,
\begin{equation}
h_{ij}=\exp\bigl(\alpha_j+X_i^{\top}\gamma+\beta_{g(i),j}\bigr),\qquad d_{ij}\sim\mathrm{Poisson}\bigl(h_{ij}E_{ij}\bigr),
\end{equation}
where $d_{ij}$ indicates death of patient $i$ in interval $j$, $E_{ij}$ is the patient's exposure time (days) in that interval, and $\beta_{g,j}=0$ for the uterine reference. This Poisson person-period likelihood is equivalent to a piecewise-exponential survival likelihood~\citep{brard,murray,li}.

For tubo-ovarian and cervical malignancy relative to uterine malignancy,
\begin{equation}
\mu_g\sim N(0,\,0.75^2),\quad \tau_g\sim\mathrm{HalfNormal}(0.35),\quad \beta_{g,j}=\mu_g+\tau_g z_{g,j},\quad z_{g,j}\sim N(0,1).
\end{equation}
The overall site association was summarized as the geometric-mean hazard ratio across the five intervals,
\begin{equation}
\mathrm{HR}_g=\exp\Bigl(\frac{1}{5}\sum_{j=1}^{5}\beta_{g,j}\Bigr).
\end{equation}
Baseline interval log hazards received $N(-7,\,2.5^2)$ priors. Scaled prognostic coefficients received $N(0,\,0.50^2)$ priors. Posterior inference used four chains with 1{,}500 warm-up and 1{,}500 retained draws per chain. Adequate convergence required rank-normalized $\hat R\le 1.01$, bulk and tail effective sample sizes (ESS) of at least 400, and zero divergences~\citep{siddique,vehtari}. Prior-sensitivity analyses used site-prior standard deviations of 0.35 and 1.25.

Bayesian standardized mortality was
\begin{equation}
R_g^{B}(365)=1-\frac{1}{N}\sum_{i=1}^{N}S^{B}\{365\mid G_i=g,\,L_i,\,\Theta\},\qquad
S^{B}\{365\mid\cdot\}=\exp\Bigl(-\sum_{j=1}^{5}h_{ij}\,\ell_j\Bigr),
\end{equation}
where $\ell_j$ is the length of interval $j$ in days and $h_{ij}$ is evaluated with $G_i$ set to $g$, computed for each posterior draw $\Theta$. We report posterior medians, 95\% CrIs, risk differences, risk ratios, and directional posterior probabilities. Posterior probabilities were kept distinct from frequentist $p$ values.

\subsection{Multiplicity, sensitivity analyses, and computational reproducibility}

The global three-phenotype frequentist test was the primary null-hypothesis test at two-sided $\alpha=0.05$. Pairwise log-rank tests used Holm adjustment. Bayesian inference formed a complementary estimation framework without a second alpha threshold. Prespecified sensitivity analyses evaluated the first five diagnosis positions, principal-diagnosis-only classification, core-site specificity, ICU and non-ICU index admissions, missing-data assumptions, and Bayesian prior sensitivity. The secondary vulvovaginal phenotype required both $n\ge 100$ and at least 20 deaths before adjusted modeling.

The data pipeline included schema validation, referential-integrity checks, phenotype-code audits, SQL script verification, deterministic checkpointing, memory monitoring, numerical convergence self-tests, and Bayesian Markov chain Monte Carlo (MCMC) diagnostics. Computational fallback was restricted to prespecified, numerically identical implementations, ensuring scientific estimands remained immutable. The power rationale followed the principle that time-to-event precision is governed by the absolute number of events rather than total sample size alone~\citep{schoenfeld}.

\section{Results}

\subsection{Cohort assembly and baseline characteristics}

\begin{figure}[t]
\centering
\includegraphics[width=0.94\textwidth,alt={Cohort flowchart: 3624 target-site diagnosis records correspond to 1715 patients; excluding 16 who were not female adults and 109 with cross-phenotype coding yields 1590 women: 768 uterine with 141 deaths, 646 tubo-ovarian with 138 deaths, and 176 cervical with 30 deaths. The second panel describes case-mix and clinical-burden adjustment, subgroup and sensitivity analyses, unavailable oncologic variables, and the 365-day survival outcomes.}]{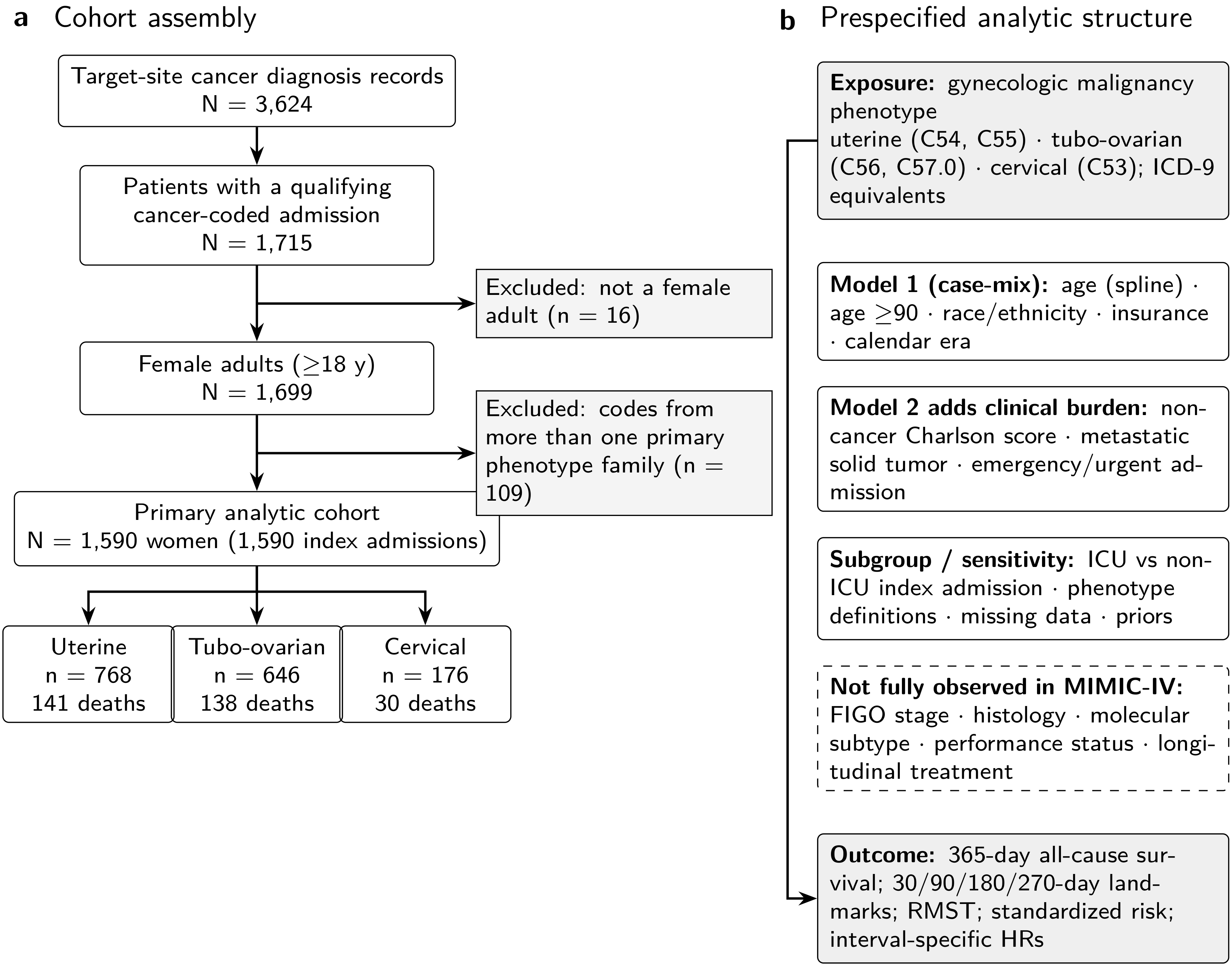}
\caption{Cohort construction and prespecified analytic structure. Panel~a shows derivation of the primary analytic cohort; the 16 exclusions are the difference between patients with a qualifying admission and female adults. Panel~b summarizes the exposure, the adjustment sets of Models~1 and~2, the subgroup and sensitivity analyses, and major oncologic constructs incompletely represented in MIMIC-IV. The schematic is an analytic framework rather than a causal-identification graph.}
\label{fig:cohort}
\end{figure}

The source phenotype extraction identified 3{,}624 target-site cancer diagnosis records corresponding to 1{,}715 patients with a qualifying cancer-coded admission. Of these, 1{,}699 were female adults; 109 women with cross-phenotype target coding were excluded, yielding a primary analytic cohort of 1{,}590 unique women and 1{,}590 unique index admissions (Figure~\ref{fig:cohort}). The final cohort comprised 768 women (48.3\%) with uterine malignancy, 646 (40.6\%) with tubo-ovarian malignancy, and 176 (11.1\%) with cervical malignancy (Table~\ref{tab:baseline}). All prespecified cohort-integrity checks passed, including one index admission per patient, no follow-up beyond 365 days, and no cross-phenotype coding in the primary cohort (Supplementary Table~S1, Panel~A).

Women with cervical malignancy were younger (median age, 56.5 years [IQR, 43.8--66.0]) than those with tubo-ovarian (64.0 [54.0--73.0]) or uterine malignancy (66.0 [59.0--74.0]; global $p<0.001$; maximum pairwise SMD, 0.72). Race/ethnicity and payer distributions also differed materially. Medicaid covered 35.8\% of women with cervical malignancy compared with approximately 14\% of the uterine and tubo-ovarian groups. Metastatic solid tumor was recorded in 60.4\% of tubo-ovarian admissions, 34.7\% of cervical admissions, and 25.7\% of uterine admissions (global $p<0.001$; maximum SMD, 0.75). Emergency/urgent presentation occurred in 45.2\%, 39.8\%, and 27.5\%, respectively; ICU admission occurred in 16.3\%, 7.4\%, and 9.9\%. Non-cancer comorbidity burden was greatest in the uterine group. In-hospital mortality was 1.7\% for uterine, 2.8\% for tubo-ovarian, and 1.7\% for cervical malignancy (Table~\ref{tab:baseline}).

\begin{table}[p]
\centering
\caption{Baseline characteristics at the index cancer-associated admission.}
\label{tab:baseline}
\footnotesize\setlength{\tabcolsep}{5pt}
\begin{tabular}{@{}L{4.230cm}ccccc@{}}
\toprule
Characteristic & Uterine & Tubo-ovarian & Cervical & Global $p$ & Max SMD\\
\midrule
Participants, n & 768 & 646 & 176 & --- & ---\\
Age at index admission, median (IQR), y & 66.0 (59.0--74.0) & 64.0 (54.0--73.0) & 56.5 (43.8--66.0) & $<$0.001 & 0.72\\
Age $\ge$90 y & 15 (2.0) & 15 (2.3) & 2 (1.1) & 0.603 & 0.09\\
\addlinespace
\multicolumn{6}{@{}l}{\emph{Race/ethnicity}}\\
\quad White & 477 (62.1) & 482 (74.6) & 88 (50.0) & $<$0.001 & 0.53\\
\quad Black & 142 (18.5) & 45 (7.0) & 34 (19.3) & & 0.37\\
\quad Hispanic/Latino & 31 (4.0) & 19 (2.9) & 17 (9.7) & & 0.28\\
\quad Asian & 31 (4.0) & 41 (6.3) & 11 (6.2) & & 0.10\\
\quad Other/Unknown & 87 (11.3) & 59 (9.1) & 26 (14.8) & & 0.17\\
\addlinespace
\multicolumn{6}{@{}l}{\emph{Insurance}}\\
\quad Medicare & 374 (48.7) & 270 (41.8) & 42 (23.9) & $<$0.001 & 0.53\\
\quad Medicaid & 111 (14.5) & 93 (14.4) & 63 (35.8) & & 0.51\\
\quad Private & 266 (34.6) & 261 (40.4) & 63 (35.8) & & 0.12\\
\quad Other/Unknown & 17 (2.2) & 22 (3.4) & 8 (4.5) & & 0.13\\
\addlinespace
\multicolumn{6}{@{}l}{\emph{Non-cancer Charlson score}}\\
\quad 0 & 370 (48.2) & 401 (62.1) & 118 (67.0) & $<$0.001 & 0.39\\
\quad 1--2 & 294 (38.3) & 193 (29.9) & 48 (27.3) & & 0.24\\
\quad $\ge$3 & 104 (13.5) & 52 (8.0) & 10 (5.7) & & 0.27\\
\addlinespace
Emergency/urgent index admission & 211 (27.5) & 292 (45.2) & 70 (39.8) & $<$0.001 & 0.37\\
ICU during index admission & 76 (9.9) & 105 (16.3) & 13 (7.4) & $<$0.001 & 0.28\\
Metastatic solid tumor & 197 (25.7) & 390 (60.4) & 61 (34.7) & $<$0.001 & 0.75\\
In-hospital death & 13 (1.7) & 18 (2.8) & 3 (1.7) & 0.336 & 0.07\\
\addlinespace
\multicolumn{6}{@{}l}{\emph{Anchor-year group}}\\
\quad 2008--2010 & 202 (26.3) & 186 (28.8) & 49 (27.8) & 0.214 & 0.06\\
\quad 2011--2013 & 161 (21.0) & 124 (19.2) & 20 (11.4) & & 0.26\\
\quad 2014--2016 & 148 (19.3) & 122 (18.9) & 44 (25.0) & & 0.15\\
\quad 2017--2019 & 141 (18.4) & 117 (18.1) & 35 (19.9) & & 0.05\\
\quad 2020--2022 & 116 (15.1) & 97 (15.0) & 28 (15.9) & & 0.02\\
\bottomrule
\end{tabular}

\smallskip
\noindent\begin{minipage}{\textwidth}\scriptsize
\emph{Note.} Values are n (\%) unless otherwise indicated. Global $p$ values are descriptive and are given once per variable. Maximum absolute pairwise SMD quantifies between-phenotype imbalance. Race/ethnicity and insurance are administrative EHR variables and are not interpreted as biological attributes. SMD, standardized mean difference; IQR, interquartile range.
\end{minipage}
\end{table}

The event-information audit documented 141, 138, and 30 deaths by day 365 in the uterine, tubo-ovarian, and cervical groups, respectively; none of the three primary phenotypes crossed the prespecified sparse-event warning threshold. Among secondary phenotype families, vulvovaginal malignancy included 86 women and 28 one-year deaths; it failed the prespecified $n\ge 100$ gate and therefore remained descriptive rather than entering an adjusted fourth-site model. Other/ambiguous female-genital malignancy included 19 women, and placental malignancy/gestational trophoblastic neoplasia included two (Table~\ref{tab:additional}, Panel~A).

\subsection{Unadjusted survival, landmark mortality, and RMST}

\begin{figure}[t]
\centering
\includegraphics[width=\textwidth,alt={Kaplan-Meier curves of one-year overall survival for uterine, tubo-ovarian, and cervical malignancy with 95 percent confidence bands and a number-at-risk table. The three curves overlap and end near 0.82, 0.79, and 0.83 survival at day 365.}]{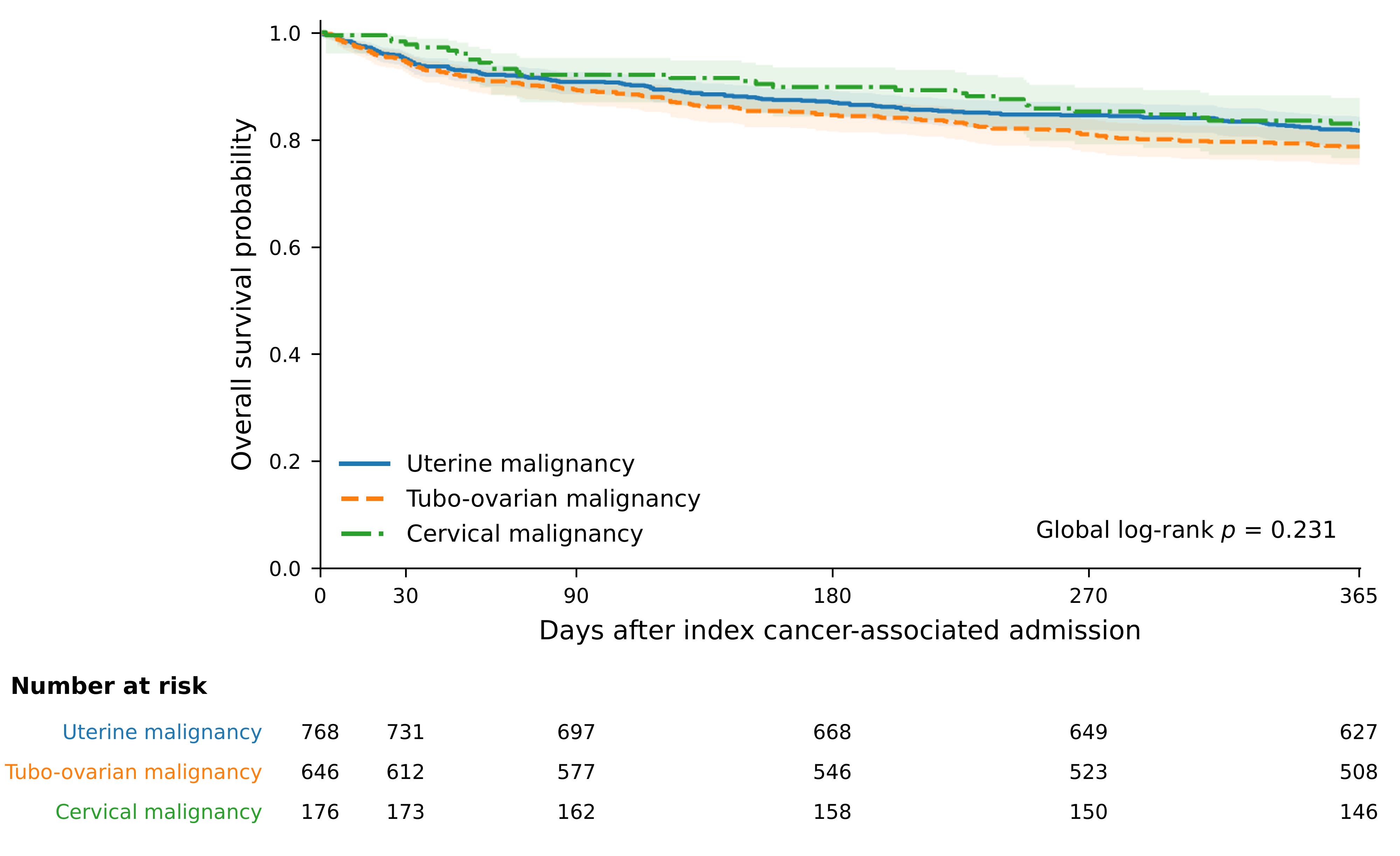}
\caption{One-year overall survival by gynecologic malignancy phenotype. Kaplan--Meier survival from the first qualifying cancer-associated admission through day 365, with Greenwood 95\% confidence bands and numbers at risk. Global log-rank $p=0.231$.}
\label{fig:km}
\end{figure}

A total of 309 women (19.4\%) died within 365 days. Kaplan--Meier survival curves overlapped substantially across the three primary phenotypes (Figure~\ref{fig:km}). Estimated 365-day mortality was 18.4\% (95\% CI, 15.8--21.3) for uterine, 21.4\% (18.4--24.7) for tubo-ovarian, and 17.0\% (12.2--23.5) for cervical malignancy (Table~\ref{tab:unadj}). The global log-rank test gave $p=0.231$; all Holm-adjusted pairwise log-rank comparisons exceeded 0.46 (Table~\ref{tab:additional}, Panel~A).

\begin{figure}[t]
\centering
\includegraphics[width=\textwidth,alt={Two panels. Panel a: cumulative all-cause mortality at 30, 90, 180, 270, and 365 days by cancer site with 95 percent confidence intervals, rising to 18.4, 21.4, and 17.0 percent at one year for uterine, tubo-ovarian, and cervical malignancy. Panel b: restricted mean survival time to 365 days of 320.5, 312.2, and 327.6 days.}]{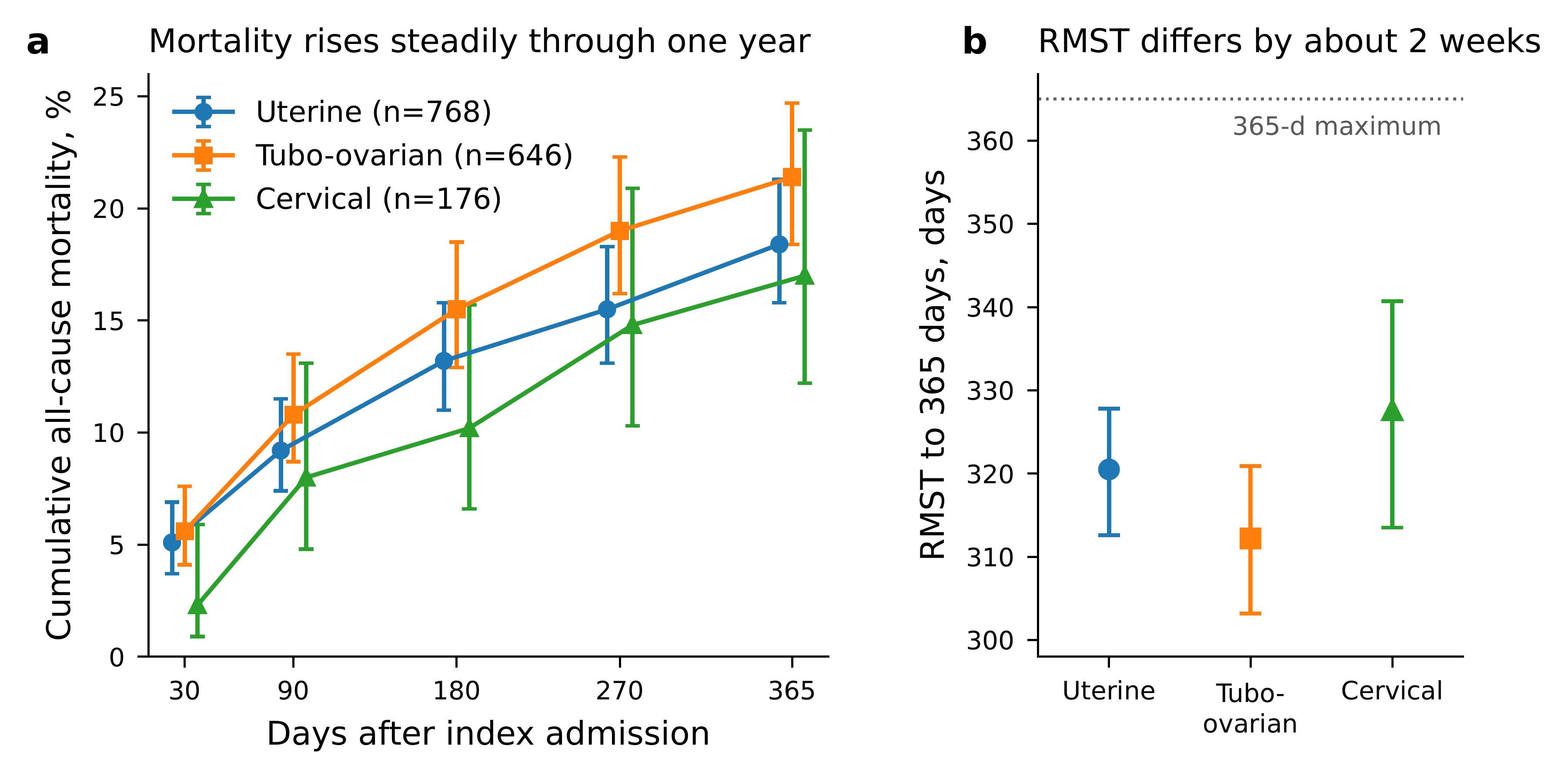}
\caption{Absolute landmark mortality and restricted mean survival time through one year. Panel~a shows 30-, 90-, 180-, 270-, and 365-day cumulative all-cause mortality with Kaplan--Meier 95\% confidence intervals; points are offset horizontally for legibility. Panel~b shows RMST through 365 days with patient-level bootstrap 95\% confidence intervals; the dotted line marks the 365-day maximum. Values are those of Table~\ref{tab:unadj}.}
\label{fig:landmark}
\end{figure}

Landmark mortality increased progressively across the year. At 30 days, mortality was 5.1\% for uterine, 5.6\% for tubo-ovarian, and 2.3\% for cervical malignancy. At 180 days, corresponding estimates were 13.2\%, 15.5\%, and 10.2\%; at 270 days, 15.5\%, 19.0\%, and 14.8\% (Table~\ref{tab:unadj}; Figure~\ref{fig:landmark}a). Median survival was not reached in any phenotype by day 365.

\begin{table}[t]
\centering
\caption{Unadjusted mortality, Kaplan--Meier survival summaries, and restricted mean survival time.}
\label{tab:unadj}
\scriptsize
\setlength{\tabcolsep}{2.5pt}
\begin{tabular}{@{}lcccccccccc@{}}
\toprule
 & & Deaths & In-hospital & \multicolumn{5}{c}{Cumulative mortality, \% (95\% CI)} & RMST to 365 d,\\
\cmidrule(lr){5-9}
Cancer site & n & by 365 d & mortality, \% & 30 d & 90 d & 180 d & 270 d & 365 d & days (95\% CI)\\
\midrule
Uterine & 768 & 141 & 1.7 & \makecell{5.1\\(3.7--6.9)} & \makecell{9.2\\(7.4--11.5)} & \makecell{13.2\\(11.0--15.8)} & \makecell{15.5\\(13.1--18.3)} & \makecell{18.4\\(15.8--21.3)} & \makecell{320.5\\(312.6--327.8)}\\
Tubo-ovarian & 646 & 138 & 2.8 & \makecell{5.6\\(4.1--7.6)} & \makecell{10.8\\(8.7--13.5)} & \makecell{15.5\\(12.9--18.5)} & \makecell{19.0\\(16.2--22.3)} & \makecell{21.4\\(18.4--24.7)} & \makecell{312.2\\(303.2--320.9)}\\
Cervical & 176 & 30 & 1.7 & \makecell{2.3\\(0.9--5.9)} & \makecell{8.0\\(4.8--13.1)} & \makecell{10.2\\(6.6--15.7)} & \makecell{14.8\\(10.3--20.9)} & \makecell{17.0\\(12.2--23.5)} & \makecell{327.6\\(313.5--340.7)}\\
\bottomrule
\end{tabular}

\smallskip
\noindent\begin{minipage}{\textwidth}\scriptsize
\emph{Note.} Mortality estimates and confidence intervals are derived from the Kaplan--Meier estimator (Greenwood variance, log--log transformation). Median survival was not reached in any group within 365 days. RMST denotes restricted mean survival time through 365 days, with patient-level bootstrap 95\% CIs. Global three-group log-rank $p=0.231$.
\end{minipage}
\end{table}

RMST through 365 days was 320.5 days (95\% CI, 312.6--327.8) for uterine, 312.2 days (303.2--320.9) for tubo-ovarian, and 327.6 days (313.5--340.7) for cervical malignancy (Table~\ref{tab:unadj}; Figure~\ref{fig:landmark}b). Thus, although tubo-ovarian malignancy had the lowest unadjusted RMST, the global survival comparison did not establish a site-level difference.

\subsection{Multivariable Cox models and standardized prognosis}

In the case-mix Cox model, tubo-ovarian malignancy was associated with a higher time-averaged hazard than uterine malignancy (HR, 1.30; 95\% CI, 1.02--1.66; $p=0.033$), whereas the cervical-versus-uterine estimate was 1.22 (0.81--1.85; $p=0.344$). The global phenotype likelihood-ratio test gave $p=0.094$ (Table~\ref{tab:cox}). After further adjustment for non-cancer Charlson burden, metastatic solid tumor, and emergency/urgent presentation, the tubo-ovarian estimate reversed direction, moving below the null by a similar magnitude on the log-hazard scale (HR, 0.76; 95\% CI, 0.57--1.00; $p=0.054$); the cervical estimate was 0.87 (0.56--1.36; $p=0.539$). The Model-2 global phenotype test gave $p=0.113$ (Table~\ref{tab:cox}; Figure~\ref{fig:hr}a).

\begin{table}[t]
\centering
\caption{Multivariable Cox regression comparing one-year mortality hazards across gynecologic malignancy phenotypes.}
\label{tab:cox}
\footnotesize\setlength{\tabcolsep}{4pt}
\begin{tabular}{@{}L{3.102cm}lcccc@{}}
\toprule
Model & Comparison vs uterine & HR (95\% CI) & $p$ & \makecell{Global site test $p$\\(likelihood ratio)} & Schoenfeld PH $p$\\
\midrule
Model 1: case-mix & Tubo-ovarian & 1.30 (1.02--1.66) & 0.033 & \multirow{2}{*}{0.094} & $<$0.001\\
 & Cervical & 1.22 (0.81--1.85) & 0.344 & & 0.343\\
\addlinespace
Model 2: + clinical burden & Tubo-ovarian & 0.76 (0.57--1.00) & 0.054 & \multirow{2}{*}{0.113} & 0.800\\
 & Cervical & 0.87 (0.56--1.36) & 0.539 & & $<$0.001\\
\bottomrule
\end{tabular}

\smallskip
\noindent\begin{minipage}{\textwidth}\scriptsize
\emph{Note.} Uterine malignancy is the reference phenotype. Model~1 includes case-mix covariates; Model~2 (clinical burden) additionally includes non-cancer Charlson score, metastatic solid tumor, and emergency/urgent admission. HRs are associational. Site-specific proportional-hazards (PH) diagnostics are reported because a constant HR can be misleading when Schoenfeld-residual tests indicate time variation. The Model-2 tubo-ovarian estimate to four decimals is 0.7576 (0.5715--1.0043). HR, hazard ratio; CI, confidence interval.
\end{minipage}
\end{table}

The proportional-hazards diagnostic was satisfactory for the tubo-ovarian coefficient in Model~2 ($p=0.800$) but strongly violated for the cervical coefficient ($p<0.001$) (Table~\ref{tab:additional}, Panel~A); several demographic and calendar-era covariates also showed time dependence (Supplementary Table~S1, Panel~C). The cervical Cox HR is therefore interpreted as a time-averaged model summary. The Bayesian time-varying model was prespecified to address this limitation directly.

\begin{figure}[t]
\centering
\includegraphics[width=\textwidth,alt={Two panels. Panel a: Cox model-standardized survival curves by cancer site over 365 days. Panel b: standardized 365-day mortality by site, comparing Cox g-computation point estimates with Bayesian posterior medians of 21.5, 17.9, and 19.6 percent and their 95 percent credible intervals.}]{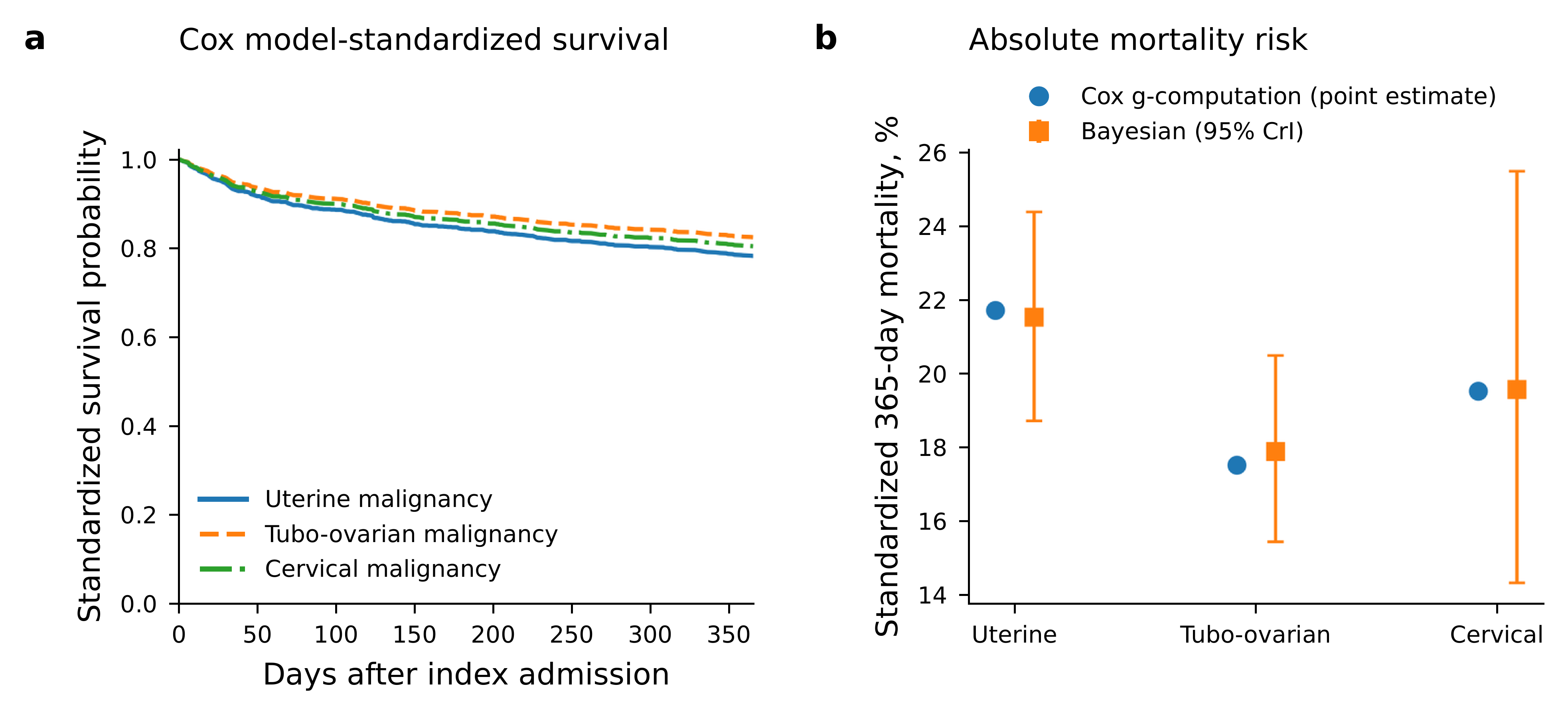}
\caption{Adjusted one-year survival and absolute mortality risk. Panel~a shows Cox Model-2 survival standardized to the empirical cohort. Panel~b compares the Cox g-computation point estimates (circles) with Bayesian standardized 365-day mortality and 95\% credible intervals (squares). Complete Bayesian absolute-risk estimates are tabulated in Table~\ref{tab:bayes}.}
\label{fig:adjusted}
\end{figure}

Cox model-standardized survival curves showed modest separation, with the lowest adjusted mortality point estimate for tubo-ovarian malignancy (Figure~\ref{fig:adjusted}a). The patient-level standardization bootstrap completed 998 of 1{,}000 replicates (Table~\ref{tab:additional}, Panel~A). Bayesian standardization, estimated independently from the piecewise-exponential model, provided the complete interval estimates for absolute one-year mortality and showed the same ordering across phenotypes (Figure~\ref{fig:adjusted}b).

\subsection{Bayesian time-varying survival and absolute risks}

The hierarchical Bayesian model converged satisfactorily: all monitored parameters met the prespecified $\hat R$, ESS, and divergence thresholds (Table~\ref{tab:additional}, Panel~A). The overall geometric-mean posterior HR for tubo-ovarian versus uterine malignancy was 0.789 (95\% CrI, 0.582--1.067), with $P(\mathrm{HR}>1)=0.059$. The corresponding cervical-versus-uterine posterior HR was 0.869 (0.533--1.385), with $P(\mathrm{HR}>1)=0.277$ (Table~\ref{tab:bayes}). These distributions favored lower hazards for tubo-ovarian malignancy after full covariate adjustment while retaining meaningful posterior mass across the null value.

\begin{table}[t]
\centering
\caption{Bayesian posterior relative associations and standardized 365-day mortality.}
\label{tab:bayes}
\footnotesize
\begin{tabular}{@{}llccc@{}}
\toprule
Estimand & Comparison & \makecell{Posterior median\\(95\% CrI)} & \makecell{Posterior\\probability} & Definition\\
\midrule
\multicolumn{5}{@{}l}{\emph{Overall relative association}}\\
\quad Geometric-mean HR & Tubo-ovarian vs uterine & 0.789 (0.582 to 1.067) & 0.059 & $\Pr(\mathrm{HR}>1)$\\
\quad Geometric-mean HR & Cervical vs uterine & 0.869 (0.533 to 1.385) & 0.277 & $\Pr(\mathrm{HR}>1)$\\
\addlinespace
\multicolumn{5}{@{}l}{\emph{Standardized absolute risk}}\\
\quad 365-day mortality risk & Uterine & 0.215 (0.187 to 0.244) & --- & ---\\
\quad 365-day mortality risk & Tubo-ovarian & 0.179 (0.154 to 0.205) & --- & ---\\
\quad 365-day mortality risk & Cervical & 0.196 (0.143 to 0.255) & --- & ---\\
\addlinespace
\multicolumn{5}{@{}l}{\emph{Standardized contrasts}}\\
\quad 365-day risk difference & Tubo-ovarian vs uterine & $-$0.036 ($-$0.076 to 0.003) & 0.034 & $\Pr(\mathrm{RD}>0)$\\
\quad 365-day risk ratio & Tubo-ovarian vs uterine & 0.831 (0.681 to 1.015) & 0.034 & $\Pr(\mathrm{RR}>1)$\\
\quad 365-day risk difference & Cervical vs uterine & $-$0.019 ($-$0.079 to 0.046) & 0.280 & $\Pr(\mathrm{RD}>0)$\\
\quad 365-day risk ratio & Cervical vs uterine & 0.910 (0.651 to 1.227) & 0.280 & $\Pr(\mathrm{RR}>1)$\\
\bottomrule
\end{tabular}

\smallskip
\noindent\begin{minipage}{\textwidth}\scriptsize
\emph{Note.} HR denotes the posterior geometric-mean hazard ratio across the five prespecified time intervals (equation~12). CrI, credible interval; RD, risk difference; RR, risk ratio. Posterior probabilities are directional posterior quantities and are not frequentist $p$ values. Absolute risks are standardized over the empirical covariate distribution.
\end{minipage}
\end{table}

Bayesian standardized 365-day mortality was 21.5\% (95\% CrI, 18.7--24.4) for uterine, 17.9\% (15.4--20.5) for tubo-ovarian, and 19.6\% (14.3--25.5) for cervical malignancy (Table~\ref{tab:bayes}; Figure~\ref{fig:adjusted}b). The posterior risk difference for tubo-ovarian versus uterine malignancy was $-3.63$ percentage points (95\% CrI, $-7.60$ to 0.30), with a risk ratio of 0.831 (0.681--1.015) and $P(\mathrm{RD}>0)=0.0335$. The cervical-versus-uterine risk difference was $-1.94$ percentage points ($-7.86$ to 4.60), with a risk ratio of 0.910 (0.651--1.227).

\begin{figure}[t]
\centering
\includegraphics[width=\textwidth,alt={Forest plots of hazard ratios versus uterine malignancy on a log scale. Panel a: Cox Model 1 and Model 2 estimates for tubo-ovarian and cervical malignancy; the tubo-ovarian estimate moves from 1.30 to 0.76. Panel b: Bayesian interval-specific posterior hazard ratios for five time intervals, all with 95 percent credible intervals that include 1.}]{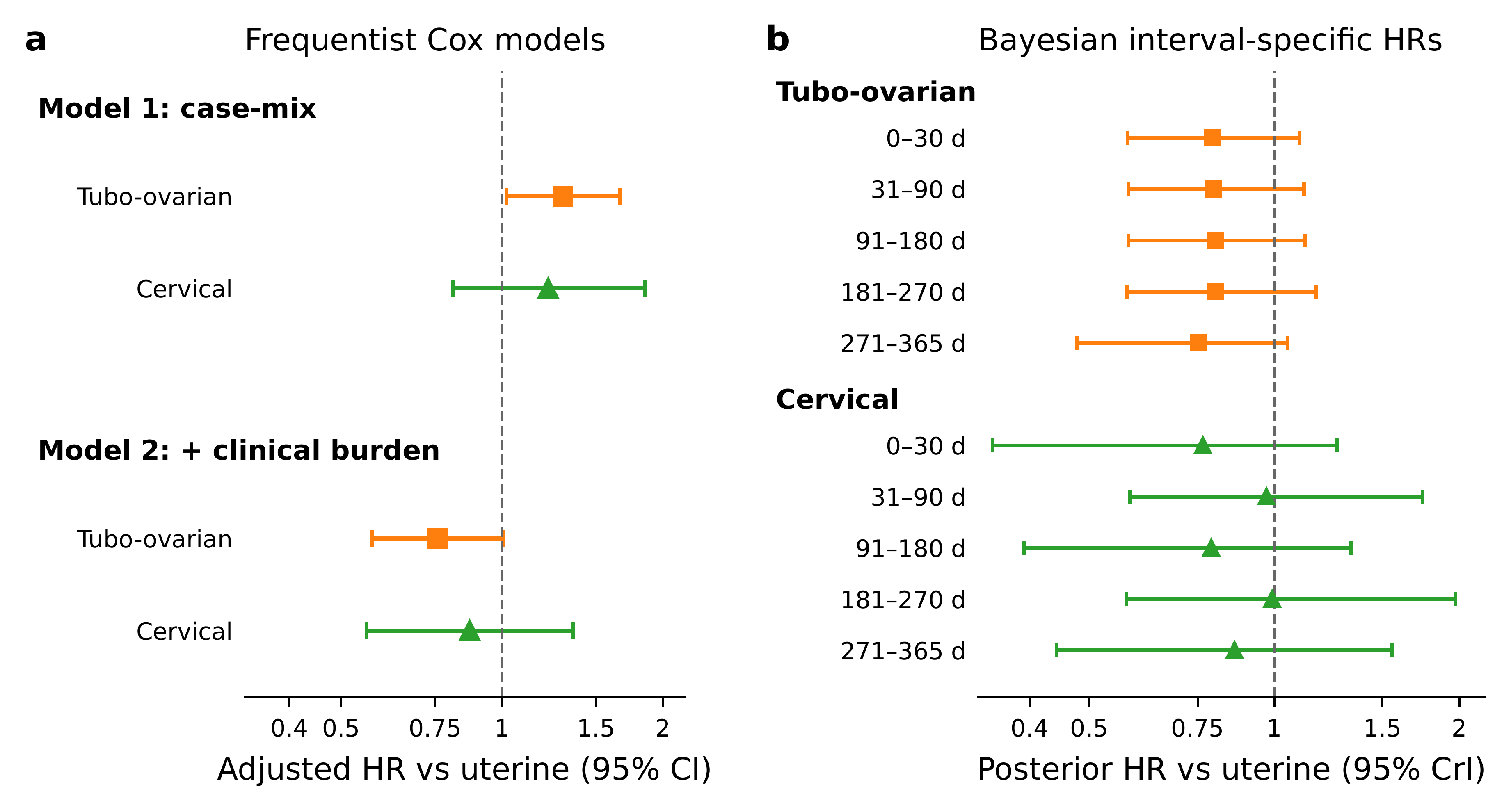}
\caption{Frequentist and Bayesian adjusted mortality associations relative to uterine malignancy. Panel~a shows Cox-model hazard ratios with robust 95\% confidence intervals for Model~1 (case-mix) and Model~2 (additionally adjusted for non-cancer Charlson score, metastatic solid tumor, and emergency/urgent admission). Panel~b shows interval-specific posterior hazard ratios (posterior medians) with 95\% credible intervals from the hierarchical Bayesian piecewise-exponential model. Both axes are logarithmic; the dashed vertical line is HR = 1.}
\label{fig:hr}
\end{figure}

Interval-specific posterior HRs for tubo-ovarian versus uterine malignancy were consistently below 1.0, ranging from 0.753 to 0.802 across the five intervals, although each 95\% CrI included 1.0. The 271--365-day estimate was 0.753 (95\% CrI, 0.477--1.050), with $P(\mathrm{HR}>1)=0.045$. Cervical interval-specific estimates were less stable and had wider CrIs, ranging from 0.765 to 0.992 (Figure~\ref{fig:hr}b; Table~\ref{tab:additional}, Panel~B). Because the hierarchical prior partially pools interval-specific effects toward each site's mean (posterior mean between-interval standard deviation $\tau$ = 0.14 for tubo-ovarian and 0.26 for cervical malignancy; Supplementary Table~S1, Panel~E), the similarity of the interval estimates partly reflects this shrinkage.

Prior-sensitivity analyses were concordant. With the more skeptical site prior (SD 0.35), the tubo-ovarian-versus-uterine posterior HR was 0.815 (95\% CrI, 0.626--1.060), and with the weaker-regularization prior (SD 1.25) it was 0.782 (0.578--1.072). Cervical estimates were 0.916 (0.620--1.310) and 0.849 (0.515--1.405), respectively. All prior-sensitivity fits passed the prespecified MCMC diagnostics (Table~\ref{tab:additional}, Panel~B).

\subsection{Missingness, multiple imputation, and robustness}

The semantic missingness audit identified no source-missing age or race values. Insurance was source-missing in 11 women (0.69\%). Race/ethnicity had explicit nonresponse in 94 women (5.91\%) and known-but-collapsed categories in 78 (4.91\%); insurance had known-but-collapsed categories in 36 women (2.26\%) (Table~\ref{tab:additional}, Panel~C; Supplementary Table~S1, Panel~H). Missingness was similar across primary phenotypes: explicit race nonresponse ranged from 5.7\% to 6.8\%, and source-missing insurance from 0.6\% to 1.1\% (Table~\ref{tab:additional}, Panel~C).

The joint missingness-pattern audit showed that 1{,}486 women (93.46\%) had neither source missingness nor explicit nonresponse in the audited race/insurance fields. The expanded race missingness/nonresponse indicator was associated with observed covariates (likelihood-ratio $p<0.001$; McFadden $R^2=0.092$), arguing against the simplest MCAR-like structure; the insurance source-missing model gave $p=0.146$ (Table~\ref{tab:additional}, Panel~C; Supplementary Table~S1, Panel~I).

Both MI scenarios completed all 30 requested imputations. Strict MI addressed 11 source-missing insurance values; expanded-MAR MI addressed 104 women when explicit race nonresponse was additionally treated as missing. Maximum FMI across the full pooled models was 0.012 for strict MI and 0.137 for expanded MI, while FMI for the primary site coefficients was below 0.005 (Table~\ref{tab:additional}, Panel~C). The strict-MI tubo-ovarian HR was 0.759 (95\% CI, 0.573--1.006; $p=0.055$); expanded-MAR MI yielded 0.750 (0.564--0.996; $p=0.047$). Cervical estimates were 0.871 (0.558--1.359) and 0.875 (0.561--1.364), respectively. Complete-case and MI estimates remained close to the primary explicit-category analysis (Supplementary Table~S1, Panel~J). The isolated $p<0.05$ value under expanded-MAR MI was treated as sensitivity evidence rather than a new primary claim.

Phenotype and care-setting sensitivity analyses likewise showed broadly stable direction for the fully adjusted tubo-ovarian contrast (Table~\ref{tab:additional}, Panel~D; Supplementary Table~S1, Panel~K). Estimates were 0.764 (95\% CI, 0.547--1.068) when cancer appeared among the first five diagnoses, 0.605 (0.404--0.907) for principal-diagnosis-only admissions, 0.750 (0.557--1.009) using core-site codes, 0.912 (0.490--1.696) among ICU admissions, and 0.719 (0.520--0.994) among non-ICU admissions. Cervical estimates remained imprecise and repeatedly demonstrated non-proportionality (Supplementary Table~S1, Panel~K). These analyses were prespecified and are interpreted collectively rather than by isolated $p$ values.

\clearpage
\begingroup\scriptsize
\setlength{\tabcolsep}{3pt}
\renewcommand{\arraystretch}{1.0}
\begin{longtable}{@{}L{2.162cm}L{2.726cm}L{6.956cm}L{3.008cm}@{}}
\caption{Key additional analyses supporting model diagnostics and prespecified robustness assessments.}\label{tab:additional}\\
\toprule
Analysis & Comparison / metric & Result & Note\\
\midrule
\endfirsthead
\multicolumn{4}{@{}l}{\emph{Table \thetable\ (continued)}}\\
\toprule
Analysis & Comparison / metric & Result & Note\\
\midrule
\endhead
\multicolumn{4}{@{}l}{\textbf{Panel A. Cohort, unadjusted survival, and model diagnostics}}\\
Secondary phenotype feasibility & Secondary and descriptive phenotypes & Vulvovaginal: n = 86, 365-d deaths = 28; other/ambiguous female genital: n = 19, deaths = 7; placental malignancy/GTN: n = 2, deaths = 0 & Vulvovaginal below the prespecified $n\ge100$ gate; all three descriptive only.\\
Pairwise log-rank & Holm-adjusted: cervical vs tubo-ovarian; cervical vs uterine; tubo-ovarian vs uterine & Holm $p$ = 0.464; 0.629; 0.464 & All adjusted pairwise $p$ values exceeded 0.46.\\
Schoenfeld rank-trend test & Tubo-ovarian vs uterine & $\rho$ = 0.014; $p$ = 0.800 & Model-2 site coefficient.\\
Schoenfeld rank-trend test & Cervical vs uterine & $\rho$ = $-$0.662; $p<0.001$ & As above.\\
Standardization bootstrap & Standardized-risk bootstrap & 998/1{,}000 replicates completed & 2 failed replicates; no ridge penalty used.\\
MCMC convergence & All monitored parameters & Max $\hat R$ = 1.0065; min bulk ESS = 1{,}376; min tail ESS = 1{,}755; divergences = 0 & All prespecified thresholds passed.\\
\addlinespace[2pt]
\multicolumn{4}{@{}l}{\textbf{Panel B. Bayesian time-varying association and prior sensitivity}}\\
Interval-specific posterior HR & Tubo-ovarian vs uterine & HR range 0.753--0.802; 271--365 d HR = 0.753 (95\% CrI 0.477--1.050), $\Pr(\mathrm{HR}>1)$ = 0.045 & Five prespecified time intervals.\\
Interval-specific posterior HR & Cervical vs uterine & HR range 0.765--0.992 & Wider intervals than tubo-ovarian.\\
Site-prior sensitivity & Tubo-ovarian vs uterine & SD 0.35: HR = 0.815 (0.626--1.060), $\Pr(\mathrm{HR}>1)$ = 0.061; SD 1.25: HR = 0.782 (0.578--1.072), $\Pr(\mathrm{HR}>1)$ = 0.062 & All sensitivity fits passed MCMC diagnostics.\\
Site-prior sensitivity & Cervical vs uterine & SD 0.35: HR = 0.916 (0.620--1.310), $\Pr(\mathrm{HR}>1)$ = 0.313; SD 1.25: HR = 0.849 (0.515--1.405), $\Pr(\mathrm{HR}>1)$ = 0.239 & As above.\\
\addlinespace[2pt]
\multicolumn{4}{@{}l}{\textbf{Panel C. Missing data and multiple imputation}}\\
Semantic missingness audit & Race/ethnicity & Source missing = 0; explicit nonresponse = 94 (5.91\%); known-other/collapsed = 78 (4.91\%) & ---\\
Semantic missingness audit & Insurance & Source missing = 11 (0.69\%); known-other/collapsed = 36 (2.26\%) & ---\\
Phenotype/\allowbreak{}joint-pattern audit & Across primary phenotypes & Race explicit nonresponse 5.7--6.8\%; insurance source missing 0.6--1.1\%; complete/no explicit nonresponse = 1{,}486 (93.46\%) & ---\\
Missingness-indicator models & Expanded race nonresponse / insurance source missing & Race McFadden $R^2$ = 0.092, LR $p<0.001$; insurance McFadden $R^2$ = 0.167, LR $p$ = 0.146 & Descriptive mechanism audit; does not establish MAR.\\
MI scenario diagnostics & Strict & Missing n = 11; imputations = 30; successful fits = 30/30; max FMI = 0.012 & Site-coefficient FMI $<$0.005.\\
MI scenario diagnostics & Expanded & Missing n = 104; imputations = 30; successful fits = 30/30; max FMI = 0.137 & Site-coefficient FMI $<$0.005.\\
Rubin-pooled Model 2 & Tubo-ovarian vs uterine & Strict HR = 0.759 (0.573--1.006), $p$ = 0.055; expanded HR = 0.750 (0.564--0.996), $p$ = 0.047 & Point estimates stable across MI assumptions.\\
Rubin-pooled Model 2 & Cervical vs uterine & Strict HR = 0.871 (0.558--1.359), $p$ = 0.542; expanded HR = 0.875 (0.561--1.364), $p$ = 0.556 & As above.\\
\addlinespace[2pt]
\multicolumn{4}{@{}l}{\textbf{Panel D. Cox sensitivity analyses, tubo-ovarian vs uterine (uterine reference)}}\\*
Phenotype definition & Cancer code among first 5 diagnoses & HR = 0.764 (0.547--1.068); $p$ = 0.115 & ---\\*
Phenotype definition & Principal cancer diagnosis only & HR = 0.605 (0.404--0.907); $p$ = 0.015 & ---\\*
Phenotype definition & Core-site codes C54/C56/C53 only & HR = 0.750 (0.557--1.009); $p$ = 0.057 & ---\\*
Care setting & Index ICU admissions & HR = 0.912 (0.490--1.696); $p$ = 0.770 & ---\\*
Care setting & Index non-ICU admissions & HR = 0.719 (0.520--0.994); $p$ = 0.046 & ---\\
\bottomrule
\end{longtable}
\smallskip
\noindent\begin{minipage}{\textwidth}\scriptsize
\emph{Note.} Only additional numerical results cited in the Results are shown; complete diagnostics and sensitivity outputs are provided in Supplementary Table~S1. CI, confidence interval; CrI, credible interval; ESS, effective sample size; FMI, fraction of missing information; GTN, gestational trophoblastic neoplasia; HR, hazard ratio; ICU, intensive care unit; LR, likelihood ratio; MAR, missing at random; MCMC, Markov chain Monte Carlo; MI, multiple imputation; SD, standard deviation of the site prior.
\end{minipage}
\endgroup

\section{Discussion}

In this cohort of 1{,}590 women hospitalized with uterine, tubo-ovarian, or cervical malignancy, approximately one in five died within one year of the index acute-care admission. Unadjusted survival differed only modestly across primary cancer phenotypes: the 365-day mortality estimates were 18.4\% for uterine, 21.4\% for tubo-ovarian, and 17.0\% for cervical malignancy, with no evidence of global separation in Kaplan--Meier survival. RMST showed the same broad pattern, with differences of at most about two weeks (15.4 days) across phenotypes over the one-year horizon. These findings indicate that once women enter an acute-care hospitalization, prognosis is shaped by a clinical state that differs from the population-at-diagnosis baseline represented in cancer registries.

The most informative finding was the change in the tubo-ovarian estimate across adjustment sets. In the case-mix model, tubo-ovarian malignancy was associated with a 30\% higher time-averaged hazard than uterine malignancy. Once non-cancer comorbidity, metastatic solid tumor, and emergency presentation were incorporated, the point estimate crossed to the opposite side of the null (HR, 0.76), and the global phenotype test remained non-significant. This reversal is clinically coherent with the marked baseline imbalance: metastatic solid tumor was recorded in 60\% of tubo-ovarian admissions compared with 26\% of uterine admissions, and emergency/urgent presentation was also more frequent. The result therefore argues against a simple interpretation in which primary anatomical site alone determines one-year prognosis after hospitalization, and is consistent with measured disease severity accounting for the unadjusted difference in risk.

That change in coefficient direction should not be read as evidence that tubo-ovarian cancer is intrinsically less lethal than uterine cancer. Population oncology consistently demonstrates major site-, stage-, histology-, and molecular-subtype differences in natural history and survival~\citep{crosbie,lheureux,cohen,bray,renz}. Contemporary treatment trials have also shown site-specific therapeutic gains under highly selected eligibility criteria~\citep{mirza,eskander,moore}. Our Model~2 conditions on metastatic disease and acute presentation---variables that may function simultaneously as prognostic severity markers, stage surrogates, and partial mediators of disease trajectory. In the absence of complete FIGO staging, histology, molecular subtype, treatment sequence, and performance status, the observed HR is best understood as a hospital-prognostic association conditional on measured acute disease burden. It is neither a causal contrast nor a conditionally transportable estimate of population cancer lethality.

The Bayesian model reinforced this interpretation while adding information that a single Cox coefficient could not supply. The posterior geometric-mean HR for tubo-ovarian versus uterine malignancy was 0.789, with 94.1\% posterior probability of a negative association, yet the 95\% CrI crossed the null value of 1. Under partial pooling across intervals, time-varying posterior HRs were consistently below 1 across the year, without a single interval providing a 95\% CrI wholly below 1. Bayesian standardized mortality suggested an absolute risk difference of approximately 3.6 percentage points favoring the tubo-ovarian phenotype after covariate standardization, but the 95\% CrI extended slightly above zero. This is a useful example of why magnitude, uncertainty, and posterior probability should be presented together rather than forcing a dichotomous inference~\citep{brard,siddique,murray,li,vehtari}.

Cervical malignancy presented a different inferential problem. Women with cervical cancer were younger and substantially more likely to have Medicaid coverage---indicating potential socioeconomic confounding---while the group contributed only 30 deaths. The fully adjusted Cox HR was close to the null, but its proportional-hazards assumption was strongly violated. The Bayesian time-varying estimates varied from approximately 0.77 to 0.99, with wide CrIs. Accordingly, the cervical result is better summarized as an absence of a stable, precisely estimated excess one-year hazard relative to uterine malignancy than as proof of equivalence. The limited effective sample size, non-proportionality, and wide posterior intervals all result in an uninformative null finding.

The distinction between population and acute-care prognosis is central. Nosological reviews of endometrial, epithelial ovarian, and cervical cancer necessarily organize prognosis around FIGO stage, histology, molecular characteristics, treatment, and disease-specific natural history~\citep{crosbie,lheureux,cohen,acog,renz}. By contrast, acute hospitalization selects patients through a healthcare-use process. Women admitted for postoperative complications, sepsis, obstruction, thromboembolism, bleeding, treatment toxicity, or advanced disease can enter the cohort at highly heterogeneous points in their cancer trajectory. Prior work on critically ill women with gynecologic malignancy and postoperative critical-care admission has shown that the acute physiologic context materially influences short-term outcomes~\citep{chen,thomakos}. Our findings extend that perspective to a hospital-wide cohort and a fixed one-year horizon, while explicitly demonstrating that acute-care survival does not recapitulate registry-derived survival curves.

The absolute-risk results are clinically important. One-year mortality remained approximately 18--21\% before adjustment and approximately 18--22\% after Bayesian standardization across the three primary phenotypes. Thus, the principal clinical message is the high mortality burden associated with a cancer-related acute hospitalization, rather than a large site-specific survival hierarchy. Risk communication at discharge and during post-acute transitions may therefore benefit from incorporating metastatic disease, comorbidity, emergency presentation, and recent acute-care severity rather than relying on the nominal cancer site. These variables are available in many EHR systems and could support future multicenter prognostic models; however, any clinical prediction tool would require temporal validation, calibration assessment, decision-curve analysis, and external transportability testing before implementation.

Our missing-data findings further support a restrained interpretation. True source missingness was minimal: race had no blank source values, insurance was missing in fewer than 1\%, and most of the apparent incompleteness reflected explicit nonresponse or administrative category collapse. The expanded missingness model indicated that race nonresponse depended on observed characteristics, making simple MCAR assumptions untenable~\citep{whiteroyston,white2011,bartlett,sterne,tarmos}. Nevertheless, strict and expanded survival-informed MI produced site coefficients nearly identical to the primary analysis and a very low fraction of missing information for the phenotype contrasts. The expanded-MAR tubo-ovarian CI narrowly excluded 1, whereas the primary and strict-MI intervals narrowly included 1. Because this change occurred within a secondary sensitivity analysis and the point estimates were nearly unchanged, it strengthens the conclusion of parameter stability rather than creating a separate significance claim.

Several features strengthen the study. The phenotype architecture was specified a priori before effect interpretation; same-family uterine and tubo-ovarian codes were combined for informational efficiency while cross-family coding was excluded. Each patient contributed a single index admission, and event-count feasibility was audited prior to modeling. Survival was reported across both relative and absolute scales through Kaplan--Meier estimates, landmark mortality, RMST, Cox models, standardized risk, and Bayesian time-varying hazards~\citep{kaplan,cox,grambsch,royston,uno,trinquart}. The Bayesian analysis utilized explicit weakly informative regularizing priors, convergence thresholds, and prior sensitivity assessments~\citep{brard,siddique,murray,li,vehtari}. Missingness was managed according to data provenance and evaluated through complete-case and survival-informed MI analyses rather than indiscriminate deterministic imputation~\citep{whiteroyston,white2011,bartlett,sterne,tarmos}. Finally, the computational pipeline incorporated schema, referential-integrity, phenotype, bootstrap, and MCMC audits, mitigating the risk of silent data corruption or software errors altering the scientific estimand.

Several limitations warrant consideration. MIMIC-IV is a single-center acute-care EHR database, so the cohort represents prognosis conditional on hospitalization rather than population incidence or cause-specific survival; accordingly, we restricted inference to hospitalized patients and prespecified a fixed 365-day mortality horizon consistent with MIMIC mortality ascertainment~\citep{johnson,physionet}. ICD-based phenotypes lack histology, FIGO staging, molecular subtype, treatment line, response status, and performance status, leaving residual confounding and exposure misclassification~\citep{record,crosbie,lheureux,cohen,acog,renz,seer}; we addressed phenotype uncertainty through prespecified principal-diagnosis, first-five-position, and core-site sensitivity analyses. C55/179 and fallopian-tube codes were deliberately grouped within clinically coherent uterine and tubo-ovarian phenotype families, with cross-phenotype coding excluded~\citep{acog,renz,seer}. All-cause mortality was used because reliable cause-specific death attribution was unavailable, making unmeasured competing risks a potential constraint~\citep{johnson,physionet}. Administrative race/ethnicity and insurance variables were evaluated through a formal missingness audit, complete-case analyses, and survival-informed MI sensitivities~\citep{whiteroyston,white2011,bartlett,sterne,tarmos}. Because proportional-hazards assumptions were violated for cervical malignancy and selected covariates, Cox estimates were complemented by RMST and a hierarchical Bayesian interval-specific survival model~\citep{grambsch,royston,uno,trinquart,brard,siddique,murray,li,vehtari}. Sparse information in the cervical group was explicitly quantified through event-count audits and reflected in wider uncertainty intervals~\citep{schoenfeld}. Multiple sensitivity analyses were prespecified for robustness rather than interpreted as independent hypothesis tests~\citep{strobe,record}. External validation in multicenter EHR cohorts linked to tumor-registry data remains necessary before broader external transportability can be assumed.

This study suggests a specific next step. Linking EHR hospitalization data to high-quality cancer-registry variables would permit decomposition of three distinct estimands: baseline oncologic prognosis, the incremental prognostic information carried by acute deterioration, and post-hospital recovery. A multicenter design capturing FIGO staging, histology, molecular subtype, treatment exposure, laboratory trajectories, organ-support intensity, and patient-reported performance status could determine whether the apparent convergence of one-year mortality across cancer phenotypes reflects true acute-care risk convergence or residual confounding by severity~\citep{crosbie,lheureux,cohen,chen,thomakos,acog,renz}. Such work should preserve both absolute-risk and time-varying estimands rather than relying on a single summary hazard ratio~\citep{grambsch,royston,uno,trinquart,austin2014,murray}. Furthermore, modeling longitudinal post-discharge trajectories---such as repeated acute-care readmissions, date-coarsened clinical events, and partial-identification sensitivity bounds under incomplete recording---can be operationalized using history-dependent recurrent- and terminal-event frameworks such as coherentSurv~\citep{coherentsurv}. When extending acute-care prognostic models to multi-site health systems or nationally representative probability samples, calibration-first statistical learning and design-consistent validation workflows such as svylearn can preserve cluster structure, evaluate transport balance, and prevent optimistic performance estimates under unequal sampling~\citep{currbiomed,svylearn}. Extending acute-care survival analyses from single-index time-to-event models to joint recurrent-and-terminal forecasting would further improve post-hospital risk stratification and dynamic patient counseling.

\section{Conclusions}

Among women hospitalized with uterine, tubo-ovarian, or cervical malignancies, nearly one in five died within one year. Across Cox regression, restricted mean survival time, hierarchical Bayesian time-varying modeling, and missing-data sensitivity analyses, no stable site-specific excess in mortality remained after accounting for metastatic disease, comorbidity, and emergency presentation. These findings indicate that an acute hospitalization represents a distinct prognostic stratum in gynecologic oncology, within which primary anatomic site gives an incomplete characterization of absolute mortality, because measured clinical burden carries much of the prognostic information. Future prognostic studies, clinical trials, and risk-stratification frameworks should distinguish acute-care survival from population-based or stage-specific survival curves and explicitly incorporate the physiologic burden and contextual acuity of hospitalization.

\section{Declarations}

\paragraph{Ethics and data governance.} MIMIC-IV contains deidentified clinical data made available through PhysioNet under established credentialing, training, and data-use requirements~\citep{johnson,physionet}. The investigators obtained authorized access and complied with the applicable PhysioNet Data Use Agreement.

\paragraph{Data and code availability.} MIMIC-IV is available to qualified investigators through PhysioNet subject to credentialing, training, and data-use requirements; the authors cannot redistribute patient-level data~\citep{johnson,physionet}. The complete reproducible analytic code and accompanying documentation are publicly archived on Figshare (doi:\href{https://doi.org/10.6084/m9.figshare.33326619}{10.6084/m9.figshare.33326619})~\citep{figshare}, which remains the exact replication archive for the analyses reported here. Generalizable recurrent- and terminal-event extensions of this workflow are implemented in the coherentSurv software~\citep{coherentsurv}.

\paragraph{Author contributions.} Sunday A. Adetunji: Conceptualization; Methodology; Study Design; Epidemiologic Methods; Statistical Analysis; Data Curation; Data Engineering; Software; Formal Analysis; Bayesian Modeling; Survival Analysis; Missing-Data Analysis; Validation; Visualization; Interpretation; Writing---Original Draft; Writing---Review \& Editing. Rhoda Oyewusi: Clinical Interpretation; Gynecologic Review; Validation; Writing---Review \& Editing. Both authors reviewed and approved the final manuscript and accept accountability for the integrity of the work.

\paragraph{Acknowledgments.} The authors acknowledge the faculty and academic advisors of the College of Health, Oregon State University, for academic training, scholarly mentorship, and methodological support. The authors also acknowledge the MIT Laboratory for Computational Physiology, Beth Israel Deaconess Medical Center, and PhysioNet for developing and maintaining MIMIC-IV and making the deidentified resource available to credentialed researchers.

\paragraph{Funding.} No external funding was received for this study.

\paragraph{Competing interests.} The authors declare no conflict of interest related to this work.


\clearpage
\appendix
\section{Supplementary material}
\setcounter{table}{0}
\renewcommand{\thetable}{S\arabic{table}}

\noindent\textbf{Supplementary Table S1.} Complete additional analyses, diagnostics, missing-data evaluations, and prespecified sensitivity analyses. This table preserves the numerical audit trail underlying the compact main-text Table~\ref{tab:additional}. Values are reproduced from the frozen production outputs and rounded for display (estimates to three or four decimals; very small $p$ values to two significant figures); no estimate has been recalculated or altered. Uterine malignancy is the reference phenotype throughout.

\scriptsize
\setlength{\tabcolsep}{3pt}

\subsection{Panel A. Cohort integrity, event information, and non-primary phenotype feasibility}
\begin{longtable}{@{}L{4.324cm}L{3.008cm}L{7.708cm}@{}}
\toprule
Check / phenotype & Result & Detail\\
\midrule
\endhead
\multicolumn{3}{@{}l}{\emph{Cohort-integrity audit (all checks passed)}}\\
Unique patients in primary cohort & 1{,}590 & Expected 1{,}590\\
Unique index admissions & 1{,}590 & Expected 1{,}590\\
Only frozen primary phenotypes & Uterine, tubo-ovarian, cervical & Expected the three primary phenotypes\\
No non-positive analysis time & Minimum 0.5 d & Expected $\ge$0.5 d\\
No follow-up beyond 365 d & Maximum 365.0 d & Expected $\le$365 d\\
No missing age & 0 & Expected 0\\
One gynecologic phenotype family per patient & 0 violations & Expected 0\\
\addlinespace
\multicolumn{3}{@{}l}{\emph{Primary phenotype event audit (deaths by 30/90/180/365 d)}}\\
Uterine malignancy & n = 768 & 39 / 71 / 101 / 141; ICU n = 76; 18.36 events per 100; no sparse-event warning\\
Tubo-ovarian malignancy & n = 646 & 36 / 70 / 100 / 138; ICU n = 105; 21.36 events per 100; no sparse-event warning\\
Cervical malignancy & n = 176 & 4 / 14 / 18 / 30; ICU n = 13; 17.05 events per 100; no sparse-event warning\\
\addlinespace
\multicolumn{3}{@{}l}{\emph{Secondary/descriptive phenotype audit (deaths by 30/90/180/365 d)}}\\
Vulvovaginal malignancy & n = 86 & 6 / 11 / 17 / 28; ICU n = 12; 365-d mortality 32.6\%; secondary if gate met; adjusted-model eligible: no\\
Other/ambiguous female genital malignancy & n = 19 & 5 / 6 / 7 / 7; ICU n = 5; 365-d mortality 36.8\%; descriptive only\\
Placental malignancy/GTN & n = 2 & 0 / 0 / 0 / 0; ICU n = 1; 365-d mortality 0\%; excluded from primary comparison\\
\bottomrule
\end{longtable}

\subsection{Panel B. Pairwise log-rank comparisons}
\begin{longtable}{@{}L{5.170cm}ccc@{}}
\toprule
Comparison & Test statistic & Raw $p$ & Holm-adjusted $p$\\
\midrule
\endhead
Cervical vs tubo-ovarian & 1.781 & 0.182 & 0.464\\
Cervical vs uterine & 0.233 & 0.629 & 0.629\\
Tubo-ovarian vs uterine & 2.025 & 0.155 & 0.464\\
\bottomrule
\end{longtable}

\subsection{Panel C. Proportional-hazards diagnostics (Model 2, scaled Schoenfeld residual rank-trend tests)}
\begin{longtable}{@{}L{6.580cm}cc@{}}
\toprule
Model-2 term & $\rho$ & $p$\\
\midrule
\endhead
Tubo-ovarian vs uterine & 0.0145 & 0.800\\
Cervical vs uterine & $-$0.6623 & $2.2\times10^{-40}$\\
Race: Black (vs White) & $-$0.4928 & $2.6\times10^{-20}$\\
Race: Hispanic/Latino & $-$0.9749 & $2.0\times10^{-202}$\\
Race: Asian & $-$0.4131 & $3.6\times10^{-14}$\\
Race: Other/Unknown & $-$0.4364 & $8.5\times10^{-16}$\\
Insurance: Medicaid (vs Medicare) & $-$0.6404 & $4.6\times10^{-37}$\\
Insurance: Private & $-$0.5302 & $8.5\times10^{-24}$\\
Insurance: Other/Unknown & $-$0.9560 & $1.7\times10^{-165}$\\
Anchor year 2011--2013 (vs 2008--2010) & $-$0.3428 & $6.0\times10^{-10}$\\
Anchor year 2014--2016 & $-$0.4828 & $1.9\times10^{-19}$\\
Anchor year 2017--2019 & 0.0332 & 0.561\\
Anchor year 2020--2022 & 0.5422 & $5.2\times10^{-25}$\\
Age B-spline basis 1 & 0.0625 & 0.274\\
Age B-spline basis 2 & 0.0092 & 0.872\\
Age B-spline basis 3 & $-$0.0538 & 0.346\\
Age B-spline basis 4 & 0.2149 & $1.4\times10^{-4}$\\
Age $\ge$90 y & 0.8233 & $1.8\times10^{-77}$\\
Non-cancer Charlson score & 0.0570 & 0.318\\
Metastatic solid tumor & 0.5371 & $1.7\times10^{-24}$\\
Emergency/urgent admission & 0.2591 & $3.9\times10^{-6}$\\
\bottomrule
\end{longtable}

\subsection{Panel D. Cox standardization bootstrap audit}
\begin{longtable}{@{}L{4.230cm}L{10.810cm}@{}}
\toprule
Item & Result\\
\midrule
\endhead
Standardized-risk bootstrap & Completed 998/1{,}000 replicates; failed replicates 50 and 92; 998 fits by statsmodels PHReg; no ridge penalty used\\
\bottomrule
\end{longtable}

\subsection{Panel E. Bayesian MCMC diagnostics and posterior parameter summaries}
\noindent Overall: maximum $\hat R$ = 1.0065; minimum bulk ESS = 1{,}375.7; minimum tail ESS = 1{,}754.7; divergences = 0; overall diagnostic pass. Interval $\alpha$ parameters are log daily baseline hazards; site $\tau$ parameters are between-interval standard deviations of the site log-hazard ratios; covariate coefficients are on the log-hazard scale. HDI, highest-density interval.
\begin{longtable}{@{}L{4.324cm}rrcrrc@{}}
\toprule
Parameter & Mean & SD & 95\% HDI & ESS bulk & ESS tail & $\hat R$\\
\midrule
\endhead
$\alpha$, 0--30 d & $-$7.490 & 0.201 & $-$7.870 to $-$7.097 & 1{,}460 & 2{,}427 & 1.0052\\
$\alpha$, 31--90 d & $-$8.111 & 0.202 & $-$8.509 to $-$7.722 & 1{,}376 & 2{,}275 & 1.0065\\
$\alpha$, 91--180 d & $-$8.576 & 0.208 & $-$8.993 to $-$8.181 & 1{,}590 & 2{,}391 & 1.0049\\
$\alpha$, 181--270 d & $-$8.792 & 0.222 & $-$9.241 to $-$8.364 & 1{,}564 & 2{,}654 & 1.0045\\
$\alpha$, 271--365 d & $-$8.916 & 0.232 & $-$9.376 to $-$8.456 & 1{,}887 & 2{,}951 & 1.0036\\
$\tau$, tubo-ovarian vs uterine & 0.143 & 0.119 & 0.006 to 0.451 & 1{,}717 & 1{,}755 & 1.0008\\
$\tau$, cervical vs uterine & 0.263 & 0.181 & 0.011 to 0.667 & 2{,}216 & 1{,}939 & 1.0012\\
Age, per 10 y & 0.191 & 0.059 & 0.076 to 0.308 & 3{,}082 & 3{,}888 & 1.0009\\
Age curvature & 0.008 & 0.029 & $-$0.049 to 0.063 & 5{,}204 & 4{,}582 & 1.0008\\
Age $\ge$90 y & 0.267 & 0.279 & $-$0.284 to 0.818 & 4{,}672 & 3{,}845 & 1.0001\\
Non-cancer CCI, per 2 points & 0.386 & 0.077 & 0.232 to 0.534 & 5{,}271 & 4{,}044 & 1.0004\\
Metastatic solid tumor & 1.038 & 0.125 & 0.796 to 1.283 & 3{,}173 & 3{,}472 & 1.0009\\
Emergency/urgent admission & 1.072 & 0.115 & 0.848 to 1.299 & 3{,}401 & 3{,}802 & 1.0005\\
Race: Black & 0.031 & 0.159 & $-$0.282 to 0.333 & 5{,}276 & 4{,}655 & 1.0011\\
Race: Hispanic/Latino & $-$0.665 & 0.310 & $-$1.285 to $-$0.082 & 7{,}721 & 4{,}726 & 1.0001\\
Race: Asian & 0.158 & 0.251 & $-$0.352 to 0.633 & 7{,}742 & 4{,}523 & 1.0010\\
Race: Other/Unknown & 0.072 & 0.181 & $-$0.289 to 0.415 & 6{,}182 & 4{,}659 & 0.9998\\
Insurance: Medicaid & $-$0.107 & 0.179 & $-$0.462 to 0.232 & 4{,}608 & 4{,}423 & 0.9999\\
Insurance: Private & $-$0.223 & 0.152 & $-$0.532 to 0.068 & 2{,}914 & 3{,}608 & 1.0008\\
Insurance: Other/Unknown & $-$0.288 & 0.320 & $-$0.940 to 0.315 & 6{,}852 & 4{,}314 & 1.0001\\
Anchor year 2011--2013 & $-$0.067 & 0.165 & $-$0.393 to 0.249 & 2{,}991 & 4{,}293 & 1.0041\\
Anchor year 2014--2016 & 0.009 & 0.163 & $-$0.313 to 0.323 & 3{,}174 & 4{,}104 & 1.0034\\
Anchor year 2017--2019 & 0.252 & 0.164 & $-$0.069 to 0.565 & 3{,}059 & 3{,}978 & 1.0018\\
Anchor year 2020--2022 & 0.352 & 0.158 & 0.032 to 0.652 & 2{,}477 & 4{,}100 & 1.0045\\
\bottomrule
\end{longtable}

\subsection{Panel F. Bayesian interval-specific hazard ratios (vs uterine malignancy)}
\begin{longtable}{@{}llcc@{}}
\toprule
Site & Interval & Posterior median HR (95\% CrI) & $\Pr(\mathrm{HR}>1)$\\
\midrule
\endhead
Tubo-ovarian & 0--30 d & 0.794 (0.578--1.100) & 0.076\\
Tubo-ovarian & 31--90 d & 0.795 (0.578--1.118) & 0.085\\
Tubo-ovarian & 91--180 d & 0.801 (0.579--1.123) & 0.090\\
Tubo-ovarian & 181--270 d & 0.802 (0.575--1.169) & 0.100\\
Tubo-ovarian & 271--365 d & 0.753 (0.477--1.050) & 0.045\\
Cervical & 0--30 d & 0.765 (0.348--1.264) & 0.155\\
Cervical & 31--90 d & 0.971 (0.581--1.743) & 0.458\\
Cervical & 91--180 d & 0.789 (0.392--1.333) & 0.198\\
Cervical & 181--270 d & 0.992 (0.575--1.969) & 0.488\\
Cervical & 271--365 d & 0.861 (0.442--1.554) & 0.301\\
\bottomrule
\end{longtable}

\subsection{Panel G. Bayesian site-prior sensitivity}
\begin{longtable}{@{}llccc@{}}
\toprule
Site-prior SD & Comparison & Posterior median HR (95\% CrI) & $\Pr(\mathrm{HR}>1)$ & Diagnostics\\
\midrule
\endhead
0.35 & Tubo-ovarian vs uterine & 0.815 (0.626--1.060) & 0.061 & Pass\\
0.35 & Cervical vs uterine & 0.916 (0.620--1.310) & 0.313 & Pass\\
1.25 & Tubo-ovarian vs uterine & 0.782 (0.578--1.072) & 0.062 & Pass\\
1.25 & Cervical vs uterine & 0.849 (0.515--1.405) & 0.239 & Pass\\
\bottomrule
\end{longtable}

\subsection{Panel H. Semantic and phenotype-specific missingness audit}
\begin{longtable}{@{}L{2.820cm}L{4.324cm}L{1.504cm}L{5.640cm}@{}}
\toprule
Variable & Source missing / explicit nonresponse / known-other (collapsed) & MI eligible & Role and primary handling\\
\midrule
\endhead
Age & 0 / 0 / 0 & No & Eligibility/continuous; required for eligibility, no imputation\\
Race (raw) & 0 / 94 (5.91\%) / 78 (4.91\%) & Yes & Baseline demographic; explicit unknown/nonresponse retained in primary analysis; MI sensitivity available\\
Insurance (raw) & 11 (0.69\%) / 0 / 36 (2.26\%) & Yes & Baseline payer; known payer categories retained; true-missing MI sensitivity available\\
Anchor-year group & 0 / 0 / 0 & No & Deidentification/calendar-era anchor; patients-table field\\
Admission type & 0 / 0 / 0 & No & Administrative context; expected non-null; audit only\\
Admission location & 0 / 0 / 0 & No & Administrative auxiliary; not a substantive-model covariate\\
Non-cancer CCI & 0 / 0 / 0 & No & Diagnosis-derived score; structural ICD definition, absence of code not imputed\\
Metastatic solid tumor & 0 / 0 / 0 & No & Diagnosis-derived indicator; structural ICD definition, absence of code not imputed\\
Emergency admission & 0 / 0 / 0 & No & Derived admission-context indicator; no routine MI\\
ICU admission & 0 / 0 / 0 & No & Structural encounter indicator; no matching ICU stay means no ICU admission, not missing\\
Death date & 0 / 0 / 0 & No & Outcome ascertainment; no recorded death means event-free at the fixed horizon, not a missing covariate\\
\addlinespace
\multicolumn{4}{@{}l}{\emph{By primary phenotype}}\\
Uterine (n = 768) & Race nonresponse 45 (5.86\%); insurance source missing 5 (0.65\%); admission location 0 & & \\
Tubo-ovarian (n = 646) & Race nonresponse 37 (5.73\%); insurance source missing 4 (0.62\%); admission location 0 & & \\
Cervical (n = 176) & Race nonresponse 12 (6.82\%); insurance source missing 2 (1.14\%); admission location 0 & & \\
\bottomrule
\end{longtable}

\subsection{Panel I. Joint missingness patterns and missingness-indicator models}
\noindent Pattern bits in order: race source missing, insurance source missing, race explicit nonresponse, insurance explicit nonresponse.
\begin{longtable}{@{}L{4.888cm}L{4.042cm}L{6.110cm}@{}}
\toprule
Item & Result & Detail\\
\midrule
\endhead
Pattern 0000 & n = 1{,}486 (93.46\%) & Complete / no explicit nonresponse\\
Pattern 0010 & n = 93 (5.85\%) & Race explicit nonresponse only\\
Pattern 0100 & n = 10 (0.63\%) & Insurance source missing only\\
Pattern 0110 & n = 1 (0.06\%) & Insurance source missing and race explicit nonresponse\\
\addlinespace
Model: race, true source missing & Missing n = 0 & Not estimable ($<$5 in a class)\\
Model: insurance, true source missing & Missing n = 11 & LR $p$ = 0.146; McFadden $R^2$ = 0.167; converged\\
Model: race, source missing + explicit nonresponse & Missing n = 94 & LR $p$ = $4.9\times10^{-8}$; McFadden $R^2$ = 0.092; converged\\
Model: insurance, source missing + explicit nonresponse & Missing n = 11 & LR $p$ = 0.146; McFadden $R^2$ = 0.167; converged\\
\bottomrule
\end{longtable}

\subsection{Panel J. Multiple-imputation and complete-case sensitivity analyses}
\noindent\emph{Scenario summary.} Strict: missing n = 11 (race 0, insurance 11); $m$ = 30; burn-in 10 iterations; 30/30 successful fits; maximum FMI = 0.0123. Expanded: missing n = 104 (race 94, insurance 11); $m$ = 30; burn-in 10; 30/30 successful fits; maximum FMI = 0.1366.

\smallskip
\noindent\emph{Rubin-pooled full Model 2.} $\beta$ and SE are on the log-hazard scale. Age B-spline basis coefficients are not individually interpretable as hazard ratios and are shown on the log-hazard scale only. FMI, fraction of missing information.

\smallskip
\subsubsection*{Strict MI (true source-missing insurance imputed; n = 11)}
\begin{longtable}{@{}L{4.324cm}rrcrr@{}}
\toprule
Term & $\beta$ & SE & HR (95\% CI) & $p$ & FMI\\
\midrule
\endhead
Tubo-ovarian & $-$0.275 & 0.144 & 0.759 (0.573--1.006) & 0.055 & $<$0.001\\
Cervical & $-$0.138 & 0.227 & 0.871 (0.558--1.359) & 0.542 & $<$0.001\\
Race: Black & 0.049 & 0.182 & 1.050 (0.735--1.500) & 0.789 & $<$0.001\\
Race: Hispanic/Latino & $-$1.098 & 0.530 & 0.334 (0.118--0.943) & 0.038 & $<$0.001\\
Race: Asian & 0.184 & 0.280 & 1.202 (0.694--2.081) & 0.511 & $<$0.001\\
Race: Other/Unknown & 0.101 & 0.202 & 1.107 (0.744--1.646) & 0.617 & $<$0.001\\
Insurance: Medicaid & $-$0.226 & 0.213 & 0.798 (0.525--1.212) & 0.290 & 0.009\\
Insurance: Private & $-$0.342 & 0.184 & 0.710 (0.495--1.018) & 0.063 & 0.012\\
Insurance: Other/Unknown & $-$0.765 & 0.610 & 0.465 (0.141--1.538) & 0.210 & 0.003\\
Anchor year 2011--2013 & 0.001 & 0.185 & 1.001 (0.697--1.439) & 0.995 & $<$0.001\\
Anchor year 2014--2016 & 0.091 & 0.182 & 1.096 (0.767--1.564) & 0.615 & $<$0.001\\
Anchor year 2017--2019 & 0.386 & 0.187 & 1.471 (1.020--2.121) & 0.039 & $<$0.001\\
Anchor year 2020--2022 & 0.483 & 0.178 & 1.622 (1.145--2.297) & 0.007 & $<$0.001\\
Age B-spline basis 1 & 11.579 & 4.394 & --- & 0.008 & $<$0.001\\
Age B-spline basis 2 & 6.980 & 3.005 & --- & 0.020 & $<$0.001\\
Age B-spline basis 3 & 9.534 & 3.624 & --- & 0.009 & $<$0.001\\
Age B-spline basis 4 & 9.176 & 3.369 & --- & 0.006 & $<$0.001\\
Age $\ge$90 y & 0.419 & 0.500 & 1.520 (0.571--4.048) & 0.402 & $<$0.001\\
Non-cancer Charlson score & 0.201 & 0.042 & 1.222 (1.125--1.328) & $1.9\times10^{-6}$ & $<$0.001\\
Metastatic solid tumor & 1.110 & 0.141 & 3.034 (2.302--3.999) & $3.3\times10^{-15}$ & $<$0.001\\
Emergency/urgent admission & 1.155 & 0.122 & 3.176 (2.499--4.035) & $3.1\times10^{-21}$ & $<$0.001\\
\bottomrule
\end{longtable}

\noindent\emph{Expanded MAR MI (explicit race nonresponse additionally treated as missing; n = 104)}
\begin{longtable}{@{}L{4.324cm}rrcrr@{}}
\toprule
Term & $\beta$ & SE & HR (95\% CI) & $p$ & FMI\\
\midrule
\endhead
Tubo-ovarian & $-$0.288 & 0.145 & 0.750 (0.564--0.996) & 0.047 & 0.005\\
Cervical & $-$0.134 & 0.227 & 0.875 (0.561--1.364) & 0.556 & 0.002\\
Race: Black & 0.029 & 0.188 & 1.029 (0.713--1.487) & 0.877 & 0.101\\
Race: Hispanic/Latino & $-$1.089 & 0.520 & 0.337 (0.121--0.933) & 0.036 & 0.049\\
Race: Asian & 0.210 & 0.285 & 1.234 (0.706--2.157) & 0.461 & 0.137\\
Race: Other/Unknown & $-$0.271 & 0.316 & 0.763 (0.410--1.418) & 0.392 & 0.068\\
Insurance: Medicaid & $-$0.186 & 0.216 & 0.831 (0.544--1.268) & 0.389 & 0.024\\
Insurance: Private & $-$0.338 & 0.184 & 0.713 (0.497--1.023) & 0.066 & 0.021\\
Insurance: Other/Unknown & $-$0.716 & 0.608 & 0.489 (0.149--1.607) & 0.238 & 0.001\\
Anchor year 2011--2013 & 0.017 & 0.186 & 1.017 (0.706--1.464) & 0.928 & $<$0.001\\
Anchor year 2014--2016 & 0.097 & 0.182 & 1.102 (0.771--1.575) & 0.593 & 0.002\\
Anchor year 2017--2019 & 0.400 & 0.187 & 1.491 (1.035--2.150) & 0.032 & 0.002\\
Anchor year 2020--2022 & 0.488 & 0.179 & 1.628 (1.147--2.311) & 0.006 & 0.002\\
Age B-spline basis 1 & 11.354 & 4.275 & --- & 0.008 & $<$0.001\\
Age B-spline basis 2 & 6.758 & 2.916 & --- & 0.020 & $<$0.001\\
Age B-spline basis 3 & 9.325 & 3.521 & --- & 0.008 & $<$0.001\\
Age B-spline basis 4 & 8.938 & 3.270 & --- & 0.006 & $<$0.001\\
Age $\ge$90 y & 0.443 & 0.500 & 1.558 (0.585--4.149) & 0.375 & $<$0.001\\
Non-cancer Charlson score & 0.201 & 0.042 & 1.223 (1.126--1.328) & $1.6\times10^{-6}$ & 0.002\\
Metastatic solid tumor & 1.110 & 0.141 & 3.033 (2.300--4.001) & $4.0\times10^{-15}$ & $<$0.001\\
Emergency/urgent admission & 1.154 & 0.122 & 3.169 (2.495--4.026) & $3.3\times10^{-21}$ & $<$0.001\\
\bottomrule
\end{longtable}

\subsubsection*{Complete-case Model 2 (site contrasts).}
\begin{longtable}{@{}llccc@{}}
\toprule
Scenario & Comparison & HR (95\% CI) & $p$ & Schoenfeld PH $p$\\
\midrule
\endhead
Strict complete case & Tubo-ovarian vs uterine & 0.756 (0.569--1.003) & 0.052 & 0.368\\
Strict complete case & Cervical vs uterine & 0.871 (0.557--1.363) & 0.546 & $1.5\times10^{-40}$\\
Expanded complete case & Tubo-ovarian vs uterine & 0.760 (0.564--1.025) & 0.072 & 0.298\\
Expanded complete case & Cervical vs uterine & 0.901 (0.567--1.433) & 0.661 & $8.7\times10^{-28}$\\
\bottomrule
\end{longtable}

\noindent\emph{Imputed-category distribution trace} (mean fraction of imputed values assigned to each level across imputations; range; number of imputations in which the level was present).
\begin{longtable}{@{}lllcc@{}}
\toprule
Scenario & Variable & Level & Mean fraction (range) & Imputations with level\\
\midrule
\endhead
Expanded & Insurance & Medicaid & 0.240 (0.091--0.364) & 25\\
Expanded & Insurance & Medicare & 0.224 (0.091--0.545) & 30\\
Expanded & Insurance & Other/Unknown & 0.091 (0.091--0.091) & 6\\
Expanded & Insurance & Private & 0.558 (0.364--0.818) & 30\\
Expanded & Race & Asian & 0.074 (0.021--0.117) & 30\\
Expanded & Race & Black & 0.145 (0.085--0.191) & 30\\
Expanded & Race & Hispanic/Latino & 0.044 (0.011--0.096) & 29\\
Expanded & Race & Other/Unknown & 0.043 (0.011--0.106) & 29\\
Expanded & Race & White & 0.697 (0.617--0.777) & 30\\
Strict & Insurance & Medicaid & 0.216 (0.091--0.545) & 29\\
Strict & Insurance & Medicare & 0.258 (0.091--0.455) & 30\\
Strict & Insurance & Other/Unknown & 0.091 (0.091--0.091) & 10\\
Strict & Insurance & Private & 0.503 (0.273--0.727) & 30\\
\bottomrule
\end{longtable}

\subsection{Panel K. Phenotype-definition and ICU/non-ICU Cox sensitivity analyses (Model 2)}
\begin{longtable}{@{}L{4.324cm}lccc@{}}
\toprule
Analysis & Comparison & Adjusted HR (95\% CI) & $p$ & Schoenfeld PH $p$\\
\midrule
\endhead
Primary phenotype definition & Tubo-ovarian & 0.758 (0.571--1.004) & 0.054 & 0.800\\
 & Cervical & 0.870 (0.558--1.357) & 0.539 & $2.2\times10^{-40}$\\
Cancer code among first 5 diagnoses & Tubo-ovarian & 0.764 (0.547--1.068) & 0.115 & $5.8\times10^{-11}$\\
 & Cervical & 0.948 (0.555--1.621) & 0.846 & $1.9\times10^{-28}$\\
Principal cancer diagnosis only & Tubo-ovarian & 0.605 (0.404--0.907) & 0.015 & 0.005\\
 & Cervical & 0.865 (0.453--1.651) & 0.660 & $2.2\times10^{-17}$\\
Core-site codes C54/C56/C53 only & Tubo-ovarian & 0.750 (0.557--1.009) & 0.057 & 0.294\\
 & Cervical & 0.839 (0.531--1.325) & 0.451 & $5.7\times10^{-42}$\\
Index ICU admissions & Tubo-ovarian & 0.912 (0.490--1.696) & 0.770 & 0.793\\
 & Cervical & 0.940 (0.297--2.978) & 0.917 & $5.9\times10^{-8}$\\
Index non-ICU admissions & Tubo-ovarian & 0.719 (0.520--0.994) & 0.046 & 0.580\\
 & Cervical & 0.956 (0.585--1.560) & 0.856 & $1.1\times10^{-16}$\\
\bottomrule
\end{longtable}

\noindent All fits used statsmodels PHReg without penalized fallback. Abbreviations: CCI, Charlson comorbidity index; CI, confidence interval; CrI, credible interval; ESS, effective sample size; FMI, fraction of missing information; GTN, gestational trophoblastic neoplasia; HDI, highest-density interval; HR, hazard ratio; ICU, intensive care unit; LR, likelihood ratio; MI, multiple imputation; PH, proportional hazards; SD, standard deviation.
\normalsize


\begingroup
\small
\begin{thebibliography}{43}
\setlength{\itemsep}{0pt}

\bibitem{johnson} Johnson AEW, Bulgarelli L, Shen L, et al. MIMIC-IV, a freely accessible electronic health record dataset. \emph{Sci Data}. 2023;10:1. doi:10.1038/s41597-022-01899-x.

\bibitem{physionet} PhysioNet. MIMIC-IV v3.1 documentation and release notes. Version 3.1; 2024.

\bibitem{strobe} von Elm E, Altman DG, Egger M, Pocock SJ, G{\o}tzsche PC, Vandenbroucke JP. The Strengthening the Reporting of Observational Studies in Epidemiology (STROBE) statement. \emph{Lancet}. 2007;370:1453--1457. doi:10.1016/S0140-6736(07)61602-X.

\bibitem{record} Benchimol EI, Smeeth L, Guttmann A, et al. The REporting of studies Conducted using Observational Routinely-collected health Data (RECORD) statement. \emph{PLoS Med}. 2015;12:e1001885. doi:10.1371/journal.pmed.1001885.

\bibitem{kaplan} Kaplan EL, Meier P. Nonparametric estimation from incomplete observations. \emph{J Am Stat Assoc}. 1958;53:457--481. doi:10.1080/01621459.1958.10501452.

\bibitem{cox} Cox DR. Regression models and life-tables. \emph{J R Stat Soc Series B}. 1972;34:187--220. doi:10.1111/j.2517-6161.1972.tb00899.x.

\bibitem{grambsch} Grambsch PM, Therneau TM. Proportional hazards tests and diagnostics based on weighted residuals. \emph{Biometrika}. 1994;81:515--526. doi:10.1093/biomet/81.3.515.

\bibitem{royston} Royston P, Parmar MKB. The use of restricted mean survival time to estimate the treatment effect in randomized clinical trials when the proportional hazards assumption is in doubt. \emph{Stat Med}. 2011;30:2409--2421. doi:10.1002/sim.4274.

\bibitem{uno} Uno H, Claggett B, Tian L, et al. Moving beyond the hazard ratio in quantifying the between-group difference in survival analysis. \emph{J Clin Oncol}. 2014;32:2380--2385. doi:10.1200/JCO.2014.55.2208.

\bibitem{trinquart} Trinquart L, Jacot J, Conner SC, Porcher R. Comparison of treatment effects measured by the hazard ratio and by the ratio of restricted mean survival times in oncology randomized controlled trials. \emph{J Clin Oncol}. 2016;34:1813--1819. doi:10.1200/JCO.2015.64.2488.

\bibitem{charlson} Charlson ME, Pompei P, Ales KL, MacKenzie CR. A new method of classifying prognostic comorbidity in longitudinal studies: development and validation. \emph{J Chronic Dis}. 1987;40:373--383. doi:10.1016/0021-9681(87)90171-8.

\bibitem{quan2005} Quan H, Sundararajan V, Halfon P, et al. Coding algorithms for defining comorbidities in ICD-9-CM and ICD-10 administrative data. \emph{Med Care}. 2005;43:1130--1139. doi:10.1097/01.mlr.0000182534.19832.83.

\bibitem{quan2011} Quan H, Li B, Couris CM, et al. Updating and validating the Charlson comorbidity index and score for risk adjustment in hospital discharge abstracts using data from 6 countries. \emph{Am J Epidemiol}. 2011;173:676--682. doi:10.1093/aje/kwq433.

\bibitem{austin2009} Austin PC. Balance diagnostics for comparing the distribution of baseline covariates between treatment groups in propensity-score matched samples. \emph{Stat Med}. 2009;28:3083--3107. doi:10.1002/sim.3697.

\bibitem{crosbie} Crosbie EJ, Kitson SJ, McAlpine JN, Mukhopadhyay A, Powell ME, Singh N. Endometrial cancer. \emph{Lancet}. 2022;399:1412--1428. doi:10.1016/S0140-6736(22)00323-3.

\bibitem{lheureux} Lheureux S, Gourley C, Vergote I, Oza AM. Epithelial ovarian cancer. \emph{Lancet}. 2019;393:1240--1253. doi:10.1016/S0140-6736(18)32552-2.

\bibitem{cohen} Cohen PA, Jhingran A, Oaknin A, Denny L. Cervical cancer. \emph{Lancet}. 2019;393:169--182. doi:10.1016/S0140-6736(18)32470-X.

\bibitem{bray} Bray F, Laversanne M, Sung H, et al. Global cancer statistics 2022: GLOBOCAN estimates of incidence and mortality worldwide for 36 cancers in 185 countries. \emph{CA Cancer J Clin}. 2024;74:229--263. doi:10.3322/caac.21834.

\bibitem{mirza} Mirza MR, Chase DM, Slomovitz BM, et al. Dostarlimab for primary advanced or recurrent endometrial cancer. \emph{N Engl J Med}. 2023;388:2145--2158. doi:10.1056/NEJMoa2216334.

\bibitem{eskander} Eskander RN, Sill MW, Beffa L, et al. Pembrolizumab plus chemotherapy in advanced endometrial cancer. \emph{N Engl J Med}. 2023;388:2159--2170. doi:10.1056/NEJMoa2302312.

\bibitem{moore} Moore K, Colombo N, Scambia G, et al. Maintenance olaparib in patients with newly diagnosed advanced ovarian cancer. \emph{N Engl J Med}. 2018;379:2495--2505. doi:10.1056/NEJMoa1810858.

\bibitem{chen} Chen X, Du D, Peng M, et al. Clinical characteristics and outcomes of critically ill women with gynecologic malignancies: a two-database retrospective study using MIMIC-IV v3.1 and eICU-CRD v2.0. \emph{BMC Womens Health}. 2026. doi:10.1186/s12905-026-04633-6.

\bibitem{thomakos} Thomakos N, Prodromidou A, Haidopoulos D, Machairas N, Rodolakis A. Postoperative admission in critical care units following gynecologic oncology surgery: outcomes based on a systematic review and authors' recommendations. \emph{In Vivo}. 2020;34:2201--2208. doi:10.21873/invivo.12030.

\bibitem{austin2014} Austin PC. The use of propensity score methods with survival or time-to-event outcomes: reporting measures of effect similar to those used in randomized experiments. \emph{Stat Med}. 2014;33:1242--1258. doi:10.1002/sim.5984.

\bibitem{acog} American College of Obstetricians and Gynecologists; Society of Gynecologic Oncology. Practice Bulletin No. 149: Endometrial cancer. \emph{Obstet Gynecol}. 2015;125:1006--1026. doi:10.1097/01.AOG.0000462977.61229.de.

\bibitem{lee2024} Lee MW, Vallejo A, Furey KB, et al. Racial and ethnic differences in early death among gynecologic malignancy. \emph{Am J Obstet Gynecol}. 2024;231:231.e1--231.e11. doi:10.1016/j.ajog.2024.03.003.

\bibitem{schoenfeld} Schoenfeld DA. Sample-size formula for the proportional-hazards regression model. \emph{Biometrics}. 1983;39:499--503. doi:10.2307/2531021.

\bibitem{brard} Brard C, Le Teuff G, Le Deley MC, Hampson LV. Bayesian survival analysis in clinical trials: what methods are used in practice? \emph{Clin Trials}. 2017;14:78--87. doi:10.1177/1740774516673362.

\bibitem{siddique} Siddique J, Aghabazaz Z. Prior ground: selection of prior distributions when analyzing clinical trial data using Bayesian methods. \emph{NEJM Evid}. 2023;2:EVIDe2300250. doi:10.1056/EVIDe2300250.

\bibitem{murray} Murray TA, Hobbs BP, Sargent DJ, Carlin BP. Flexible Bayesian survival modeling with semiparametric time-dependent and shape-restricted covariate effects. \emph{Bayesian Anal}. 2016;11:381--402. doi:10.1214/15-BA954.

\bibitem{li} Li Y, Gail MH, Preston DL, Graubard BI, Lubin JH. Piecewise exponential survival times and analysis of case-cohort data. \emph{Stat Med}. 2012;31:1361--1368. doi:10.1002/sim.4441.

\bibitem{vehtari} Vehtari A, Gelman A, Simpson D, Carpenter B, B{\"u}rkner PC. Rank-normalization, folding, and localization: an improved $\hat R$ for assessing convergence of MCMC. \emph{Bayesian Anal}. 2021;16:667--718. doi:10.1214/20-BA1221.

\bibitem{renz} Renz M, Friedlander M, Berek JS. Cancer of the ovary, fallopian tube, and peritoneum: 2025 update. \emph{Int J Gynaecol Obstet}. 2025;171(Suppl 1):6--35. doi:10.1002/ijgo.70282.

\bibitem{seer} National Cancer Institute, Surveillance, Epidemiology, and End Results Program. Female-genital cancer ICD-9/ICD-10 site mappings.

\bibitem{whiteroyston} White IR, Royston P. Imputing missing covariate values for the Cox model. \emph{Stat Med}. 2009;28:1982--1998. doi:10.1002/sim.3618.

\bibitem{white2011} White IR, Royston P, Wood AM. Multiple imputation using chained equations: issues and guidance for practice. \emph{Stat Med}. 2011;30:377--399. doi:10.1002/sim.4067.

\bibitem{bartlett} Bartlett JW, Seaman SR, White IR, Carpenter JR. Multiple imputation of covariates by fully conditional specification: accommodating the substantive model. \emph{Stat Methods Med Res}. 2015;24:462--487. doi:10.1177/0962280214521348.

\bibitem{sterne} Sterne JAC, White IR, Carlin JB, et al. Multiple imputation for missing data in epidemiological and clinical research: potential and pitfalls. \emph{BMJ}. 2009;338:b2393. doi:10.1136/bmj.b2393.

\bibitem{tarmos} Lee KJ, Tilling KM, Cornish RP, et al. Framework for the treatment and reporting of missing data in observational studies: the TARMOS framework. \emph{J Clin Epidemiol}. 2021;134:79--88.

\bibitem{figshare} Adetunji SA. Reproducible survival analysis code for one-year outcomes after acute-care hospitalization in uterine, tubo-ovarian, and cervical malignancies [software]. Figshare; 2026. doi:10.6084/m9.figshare.33326619.

\bibitem{coherentsurv} Adetunji SA, Adetunji OA. coherentSurv: coherent survival modelling and dynamic forecasting for recurrent and terminal events in R and Python. arXiv preprint arXiv:2611.32075 [stat.CO]; 2026. doi:10.48550/arXiv.2611.32075.

\bibitem{currbiomed} Adetunji SA, Oyewusi RO, Balogun T, Adetunji B, Adetunji OC. Design-consistent statistical learning for rare survey outcomes: a cardiovascular-kidney-metabolic multimorbidity plasmode benchmark in women. \emph{Current Biomedicine}. 2027;5(1):7--23 (published online 2026). doi:10.29244/currbiomed.5.1.7.

\bibitem{svylearn} Adetunji SA, Adetunji OA. svylearn: design-consistent statistical learning, calibration, and inference for complex surveys. arXiv preprint arXiv:2611.36783 [stat.CO]; 2026. R package version 0.3.1, \url{https://github.com/setrojalabs/svylearn}.

\end{thebibliography}
\endgroup
\end{document}